\documentclass[%
 aip,
 jcp,%
 amsmath,amssymb,
reprint,%
 superscriptaddress,%
]{revtex4-2}

\usepackage[utf8]{inputenc}
\usepackage[T1]{fontenc}
\usepackage{tgtermes}%
\usepackage[]{tgheros} %
\usepackage{graphicx}%
\usepackage{mathtools}%
\usepackage{multirow}
\usepackage{tikz}%
\usepackage{xcolor}
\usepackage[hyperfootnotes=false]{hyperref}
\hypersetup{
    colorlinks,
    linkcolor={blue},
    citecolor={blue},
    urlcolor={blue}
}

\DeclareUnicodeCharacter{03C9}{\ensuremath{\omega}}
\AtBeginDocument{\def\selectlanguage#1{}}
\newcommand{\siref}[1]{\textcolor{blue}{#1}} %

\makeatletter
\def\frontmatter@title@format{\Large\sffamily\bfseries\raggedright\parskip\z@skip}
\def\frontmatter@above@affiliation@script{\vspace{\medskipamount}\frontmatter@@indent}
\makeatother

\begin{document}
\raggedbottom

\title{What is the best density functional for adsorption? Assessment on CADS36}

\author{Giaan Kler-Young}
\affiliation{Yusuf Hamied Department of Chemistry, University of Cambridge, Cambridge CB2 1EW, United Kingdom}
\affiliation{Lennard-Jones Centre, University of Cambridge, Trinity Ln, Cambridge, CB2 1TN, United Kingdom}
\author{Flaviano Della Pia}
\affiliation{Group of Characterization of Materials, Departament de Física, Universitat Politècnica de Catalunya, Campus Diagonal Besòs, Av. Eduard Maristany 10–14, 08019 Barcelona, Spain}
\affiliation{Research Center in Multiscale Science and Engineering, Universitat Politècnica de Catalunya, Campus Diagonal Besòs, Av. Eduard Maristany 10–14, 08019 Barcelona, Spain}
\author{Timo Lebeda}
\affiliation{Yusuf Hamied Department of Chemistry, University of Cambridge, Cambridge CB2 1EW, United Kingdom}
\affiliation{Lennard-Jones Centre, University of Cambridge, Trinity Ln, Cambridge, CB2 1TN, United Kingdom}
\author{G\'abor Cs\'anyi}
\email{csanyi@mpip-mainz.mpg.de}
\affiliation{Yusuf Hamied Department of Chemistry, University of Cambridge, Cambridge CB2 1EW, United Kingdom}
\affiliation{Lennard-Jones Centre, University of Cambridge, Trinity Ln, Cambridge, CB2 1TN, United Kingdom}
\affiliation{Max Planck Institute for Polymer Research, Ackermannweg 10, Mainz, Germany}
\author{Fabian Berger}
\email{fb593@cam.ac.uk}
\affiliation{Yusuf Hamied Department of Chemistry, University of Cambridge, Cambridge CB2 1EW, United Kingdom}
\affiliation{Lennard-Jones Centre, University of Cambridge, Trinity Ln, Cambridge, CB2 1TN, United Kingdom}
\affiliation{Max Planck Institute for Polymer Research, Ackermannweg 10, Mainz, Germany}
\author{Angelos Michaelides}
\email{am452@cam.ac.uk}
\affiliation{Yusuf Hamied Department of Chemistry, University of Cambridge, Cambridge CB2 1EW, United Kingdom}
\affiliation{Lennard-Jones Centre, University of Cambridge, Trinity Ln, Cambridge, CB2 1TN, United Kingdom}

\begin{abstract}
Density functional theory has provided insight into a multitude of chemical and physical questions, but its accuracy depends on the density functional approximation (DFA) and dispersion treatment.
This is particularly relevant for adsorption of molecules on surfaces, where the opposing requirements imposed by molecules and solids challenge the reliability of DFAs.
However, assessments of DFAs for adsorption remain scattered across the literature, and several modern DFAs that have shown promise in other domains remain unassessed.
This work curates two decades of high-accuracy calculations for surface adsorption into a unified reference set, CADS36 (Computed Adsorption on Diverse Surfaces), and evaluates 29 DFAs against its 36 adsorbate--surface combinations.
The five best-performing DFAs, with similar performance, are HSE06-D3(0), HSE06-MBDNL, PBE-MBDNL, B86bPBE-XDM and PBE-XDM. 
While the best-performing DFA is a hybrid, we see no systematic improvement in performance at higher rungs of Jacob's ladder.
The best-performing DFAs achieve a mean absolute percentage error (MAPE) of 15--20\% 
and a mean absolute error (MAE) of 55--65~meV. 
Accuracy varies substantially across systems for all DFAs, as reflected in the sizable standard deviations of absolute errors.
Moreover, we find that errors on CADS36 are only moderately correlated with those on two related molecular benchmarks, indicating that CADS36 probes aspects of DFA performance not captured elsewhere.
Our findings highlight the need for additional reference data to enable improved assessments of DFA performance for interfaces, and for interacting surfaces to be routinely considered in the design and assessment of DFAs. \\

\noindent \textit{The following article has been submitted to The Journal of Chemical Physics. After it is published, it will be found at} \url{https://pubs.aip.org/aip/jcp}.
\end{abstract}

\maketitle

\section{Introduction}

Pauli is said to have remarked that God made the bulk, and surfaces were invented by the devil. 
Yet surfaces and interfaces are everywhere in the natural and technological world, %
and understanding how they interact with their environment is essential both to rationalizing phenomena and designing new materials with desired properties.
The basic quantity which underpins this interaction is the energy of adsorption of a species onto a surface.
In heterogeneous catalysis, the adsorption strength of reactants is closely related to the rate of reaction through the Sabatier principle.\cite{medford_sabatier_2015}
In many porous materials, the strength of adsorption decides which species are taken up and which pass through, enabling molecular sieving.\cite{li_selective_2009,perez-botella_zeolites_2022} 
Adsorption likewise governs how much of a given species a sorbent will hold\cite{thommes_physisorption_2015} for applications like CO$_2$ capture, clean water harvesting or environmental decontamination.

Among the available techniques for investigating adsorption, experiments are crucial for probing how real surfaces behave.\cite{ertl_reactions_2008} 
At the same time, atomistic simulations can obtain a direct measure of the adsorbate--surface interaction with precise control over surface coverage, the presence of defects, and which exact interaction is being measured,\cite{norskov_towards_2009} without depending on models such as isotherms needed to interpret experiments.\cite{campbell_enthalpies_2013} 
And among theoretical methods, density functional theory (DFT) remains the workhorse of materials and surface science, due to its generally favorable balance between accuracy and computational demand. 
With the emergence of machine learning methods for modeling surfaces, including of pre-trained and general purpose models, DFT has moreover taken on a new role as the source of the data on which these models are trained,\cite{yuan_foundation_2026,batatia_foundation_2025} so its accuracy for interfaces carries over into them.\cite{peuch_assessing_2026,kempen_how_2026} 
Despite recent advances in the computational cost and applicability of many-body methods to surfaces,\cite{shi_many-body_2023,lau_regional_2021, schafer_local_2021,sauer_ab_2019,sheldon_hybrid_2024}
DFT remains far more routinely affordable, especially at the generalized gradient approximation (GGA) or meta-GGA level.\cite{norskov_density_2011,araujo_adsorption_2022,shi_accurate_2025}
Consequently it is becoming increasingly important to ask: how accurate is DFT for adsorption, and which methods within DFT are the most accurate?

Within DFT, there are many hundreds of density functional approximations (DFAs) available to approach the unknown exact exchange--correlation functional.\cite{lehtola_recent_2018}
The available DFAs can further be paired with a large number of dispersion corrections to account for dispersion interactions that most DFAs lack.\cite{klimes_perspective_2012}
DFAs are conventionally organized by the ingredients used according to the Jacob's ladder of DFT,\cite{perdew_jacobs_2001} however unlike for correlated wavefunction methods, adding ingredients carries no guarantee that accuracy improves for a given system.\cite{goerigk_look_2017,mardirossian_thirty_2017}
As each DFA uses different constructions to approximate exchange and correlation from various features of the Kohn--Sham orbitals, its performance is also sensitive to a system's electronic structure.\cite{cohen_insights_2008,kim_understanding_2013,harvey_accuracy_2006}
Thus, to be able to make statements about a specific system, one needs benchmark data that covers its region of chemical space.
It follows that which DFAs appear best suited depends on which benchmark data are consulted, and on which property is the primary target.
Based on benchmark data available for general properties of solids, 
the GGA functional PBE has become a particularly common choice for solid-state simulations,\cite{perdew_generalized_1996, kurth_molecular_1999, paier_perdewburkeernzerhof_2005,haas_calculation_2009} alongside the related PBEsol.\cite{perdew_restoring_2008,csonka_assessing_2009,zhang_performance_2018}
Conversely, when considering large main-group molecular chemistry databases, a historically popular candidate has been the hybrid functional B3LYP,\cite{becke_densityfunctional_1993,stephens_ab_1994} or more recently range-separated hybrids such as $\omega$B97M-V.\cite{mardirossian_b97m-v_2016,mardirossian_thirty_2017}

The tension between describing both solids and molecules becomes particularly apparent for adsorption, which lies at their intersection. 
This is exemplified in the PBEsol functional, which is constructed to improve bulk properties such as lattice constants and the theoretical jellium surface energy, but this leads to substantial overbinding of molecules.\cite{perdew_restoring_2008}
A benchmark against RPA adsorption energies showed that GGA-level and hybrid DFAs struggle to describe both surface energies and adsorption energies for CO on transition metals well at the same time.\cite{schimka_accurate_2010}
Dispersion poses a further difficulty when describing adsorption, since the interaction between an adsorbate and a surface involves the collective electronic response of the substrate, which pairwise or three-body dispersion corrections developed for molecular chemistry may not describe accurately.\cite{zaremba_van_1976,ruiz_density-functional_2016,ambrosetti_wavelike_2016}
Dispersion interactions are also screened by solids, especially metals, which may reduce their contribution to adsorption compared to what dispersion corrections predict.\cite{zaremba_van_1976,ruiz_density-functional_2012}
There is accordingly no reason to expect a DFA selected on molecular or bulk benchmarks to perform well for adsorption.

Some DFAs have been developed with surface adsorption explicitly in mind, such as RPBE,\cite{hammer_improved_1999} BEEF-vdW,\cite{wellendorff_density_2012} and optMS-rVV10,\cite{kothakonda_toward_2026} but these were designed or parametrized with reference to a small number of experimental adsorption energies.
Another approach of great general interest for overcoming accuracy trade-offs has been admixing exact exchange to yield hybrid DFAs.
This reduces self-interaction errors and, compared to GGAs, can improve molecular properties,\cite{goerigk_thorough_2011,mardirossian_thirty_2017} reaction barriers,\cite{lynch_how_2001} structural properties and band gaps of solids,\cite{marsman_hybrid_2008} CO site preference on metals,\cite{marsman_hybrid_2008,stroppa_co_2007} adsorbate--surface energy level alignment,\cite{liu_energy_2017,biller_electronic_2011} and transition metal--oxygen bond strengths,\cite{moltved_performance_2019}
but can worsen atomization energies of solids,\cite{marsman_hybrid_2008} and in metals overestimate band widths and open spurious pseudo-gaps.\cite{paier_screened_2006} 
Therefore, beyond some individual cases,\cite{marsman_hybrid_2008, stroppa_co_2007,mallikarjun_sharada_adsorption_2019,shi_practical_2026,schimka_accurate_2010} it is not clear whether hybrid DFAs lead to better or worse adsorption energies in general.
An approach which emulates the screening of exchange interactions in solids, and reduces computational cost, is that of screened hybrids, of which the HSE functionals are the most widely used.\cite{heyd_hybrid_2003,krukau_influence_2006}
Additionally, several DFAs that have shown promise in other domains have not yet been benchmarked for adsorption.\cite{price_xdm-corrected_2023,mardirossian_b97m-v_2016}

To assess which are the most accurate methods for surfaces and adsorption, benchmark data exist from both experiments and theory.
Some databases have been constructed from experimental data for transition metal surfaces, over which a small number of DFAs have been evaluated.\cite{wellendorff_benchmark_2015,mallikarjun_sharada_adsorption_2019,gautier_molecular_2015,duanmu_validation_2017}
While experimental data enable comparison to real systems, 
this may also conflate the accuracy of a DFA with possible differences in structure and coverage, with thermal and anharmonic contributions which cannot necessarily all be corrected for, with deviations of real samples from the idealized model, and with the uncertainties of the measurement.
Conversely, comparison to theoretical reference data can isolate the effect of a method itself.
Among theoretical reference methods, coupled cluster theory with single, double, and perturbative triple excitations (CCSD(T)) and fixed-node diffusion quantum Monte Carlo (FN-DMC) are regarded as the most accurate electronic structure methods which can be used for surfaces.
FN-DMC can be applied directly to periodic systems, and recent theoretical and algorithmic developments have rendered it a more routinely usable and reliable reference method for surfaces. \cite{shi_many-body_2023,tsatsoulis_comparison_2017}
CCSD(T) adsorption energies are commonly obtained through cluster or embedding approaches for cost reasons.\cite{sauer_ab_2019,shi_many-body_2023}
The random phase approximation (RPA) offers a computationally less demanding route to high quality adsorption energies,\cite{ren_random-phase_2012} although it is known to systematically underbind some types of systems unless corrected by single-excitation contributions (RPA+RSE).\cite{ren_beyond_2011,klimes_singles_2015}

The disadvantage of theoretical benchmark data is that they are expensive to generate and have therefore historically been scarce, and care is still needed in assessing the accuracy of a given reference value. 
DFA benchmarks against theoretical data have generally involved looking at how a handful of DFAs perform for one specific system, or a few similar systems, for which a reference adsorption energy is available.
There has been a growing number of such benchmarks in the past two decades.\cite{shi_accurate_2025,schmidt_benchmark_2018,della_pia_interaction_2025,garrido_torres_adsorption_2017,fanta_resolution_2025,li_understanding_2023,zen_toward_2016,al-hamdani_how_2017,tsatsoulis_comparison_2017,klimes_efficient_2019,windeck_how_2026,advincula_how_2026}
These benchmarks remain scattered across the literature, however, and they have not been assembled into a common reference set against which DFAs can be assessed easily across different types of surfaces.

In this work, we leverage the accumulation of theoretical reference values for adsorption over the past two decades to create a unified dataset, which we term CADS36 (Computed Adsorption on Diverse Surfaces).
The dataset comprises 36 adsorbate--surface combinations across layered, porous, ionic, and metallic surfaces, each with a reference adsorption energy from FN-DMC, embedded CCSD(T), or (singles-corrected) RPA.
We use this dataset to assess the performance of 29 DFAs.

\section{Results}

\subsection{The CADS36 dataset}
\label{sec:Dataset}

{\renewcommand{\arraystretch}{0.2}
\begin{table*}[tb]
\caption{Overview of the CADS36 dataset. Table entries are grouped by surface. 
The adsorption energy ($E_\mathrm{{ads}}$) column gives the adsorption energies of adsorbates in that row in the same order as the adsorbate names.
The abbreviation ``embd. $\delta$CCSD(T)'' refers to embedded CCSD(T) correction schemes.
All FN-DMC and embd. $\delta$CCSD(T) values come with stochastic error bars, however we choose not to list them here to avoid having the values without error quantifications appear more certain by comparison.
}
\fontsize{9}{11}\selectfont\renewcommand{\footnotesize}{\fontsize{8}{9.5}\selectfont}
\resizebox{\linewidth}{!}{%
\begin{tabular}{llllll}
\hline
Surface & Adsorbates & Level of theory & \begin{tabular}[c]{@{}l@{}}$E\mathrm{_{ads}}$ (meV)\rule{0pt}{2.6ex} \\ (by adsorbate)\rule[-1.4ex]{0pt}{0pt}\end{tabular} & Ref. & Example structures \\
\hline
\textit{Layered}\rule{0pt}{2.3ex} &  &  &  &  & \multirow{9}{*}{%
\begin{tikzpicture}[inner sep=0pt]
  \node[anchor=south west] (a) at (0,0) {\includegraphics[height=1.3cm]{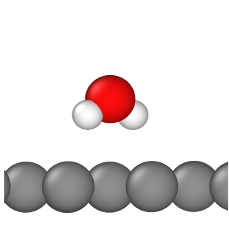}};
  \node[anchor=south west] (b) at (1.6,0) {\includegraphics[height=1.3cm]{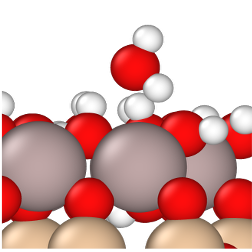}};
  \node[anchor=base] at (a.center |- 0,1.2) {\footnotesize Graphene};
  \node[anchor=base] at (b.center |- 0,1.36) {\footnotesize Kaolinite};
\end{tikzpicture}} \\
Graphene & H$_{2}$O, CO$_2$, H & FN-DMC & $-99$, $-152$, $-691$ & \citenum{brandenburg_physisorption_2019},\citenum{della_pia_interaction_2025}, \citenum{dumi_binding_2022} &  \\
hBN & H$_{2}$O & FN-DMC & $-95$ & \citenum{al-hamdani_properties_2017} &  \\
MoS$_{2}$ & H$_{2}$O & RPA+RSE & $-168$ & \citenum{li_understanding_2023} &  \\
WSe$_{2}$ & H$_{2}$O & RPA+RSE & $-107$ & \citenum{li_understanding_2023} &  \\
Graphene+Na & H$_{2}$ & FN-DMC & $-162$ & \citenum{al-hamdani_unraveling_2023} &  \\
Kaolinite   (Si face) & H$_{2}$O, CH$_{3}$OH & FN-DMC & $-184$, $-250$ & \citenum{zen_toward_2016} &  \\
Kaolinite   (Al face) & H$_{2}$O, CH$_{3}$OH & FN-DMC & $-648$, $-694$ & \citenum{zen_toward_2016} &  \\
\hline
\textit{Porous}\rule{0pt}{2.3ex} &  &  &  &  & \multirow{4}{*}[1.8pt]{%
\begin{tikzpicture}[inner sep=0pt, baseline=0pt]
  \node[anchor=south west] (a) at (0,0.15) {\includegraphics[height=1.1cm]{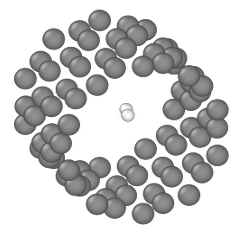}};
  \node[anchor=south west] (b) at (1.5,0.1) {\includegraphics[height=0.99cm]{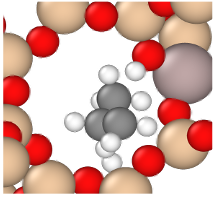}};
  \node[anchor=north east] at ([xshift=5pt, yshift=0.05cm]a.north east) {\footnotesize CNT};
  \node[anchor=base] at (b.center |- 0,1.21) {\footnotesize Chabazite};
\end{tikzpicture}} \\
Carbon   nanotube (in) & H$_{2}$, H$_{2}$O & FN-DMC & $-115$, $-244$ & \citenum{al-hamdani_how_2017} &  \\
Carbon   nanotube (out) & H$_{2}$, H$_{2}$O & FN-DMC & $-26$, $-80$ & \citenum{al-hamdani_how_2017} &  \\
Chabazite & H$_{2}$O, ethene, propane & RPA+GWSE & $-851$, $-540$, $-506$ & \citenum{klimes_efficient_2019} &  \\
\hline
\textit{Ionic}\rule{0pt}{2.3ex} &  &  &  &  & \multirow{7}{*}[2.9pt]{%
\begin{tikzpicture}[inner sep=0pt]
  \node[anchor=south west] (a) at (0,0) {\includegraphics[height=1.6cm]{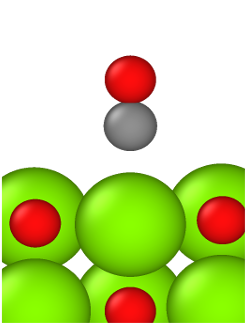}};
  \node[anchor=south west] (b) at (1.55,0) {\includegraphics[height=1.4cm]{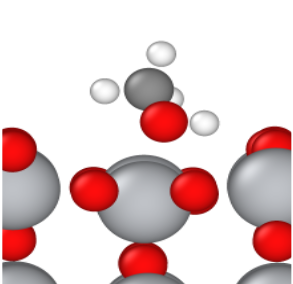}};
  \node[anchor=west] at ([xshift=0.25cm]a.center |- 0,1.1) {\footnotesize MgO};
  \node[anchor=south west] at ([yshift=-7pt]b.north west) {\footnotesize TiO$_{2}$};
\end{tikzpicture}} \\
TiO$_{2}$ (rutile) & CH$_{4}$, CO$_{2}$, H$_{2}$O, CH$_{3}$OH & embd. $\delta$CCSD(T) & $-269$, $-493$, $-1310$, $-1634$ & \citenum{shi_accurate_2025} &  \\
TiO$_{2}$ (anatase) & H$_{2}$O, NH$_{3}$ & embd. $\delta$CCSD(T) & $-1208$, $-1377$ & \citenum{shi_accurate_2025} &  \\
MgO & \begin{tabular}[t]{@{}l@{}}CO, CH$_{4}$, ethane, H$_{2}$O, \\      N$_{2}$O,   benzene, NH$_{3}$\end{tabular} & embd. $\delta$CCSD(T) & \begin{tabular}[t]{@{}l@{}}$-207$, $-122$, $-175$, $-703$, \\      $-256$, $-446$, $-657$\end{tabular} & 
\citenum{shi_accurate_2025} &  \\
NaCl & H$_{2}$O & embd. $\delta$CCSD(T) & $-487$ & \citenum{li_how_2008} &  \\
\hline
\textit{Metals}\rule{0pt}{2.3ex} &  &  &  &  & \multirow{4}{*}[2pt]{%
\begin{tikzpicture}[inner sep=0pt]
  \node[anchor=south west] (a) at (0,0) {\includegraphics[height=1.2cm]{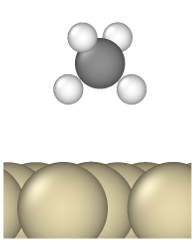}};
  \node[anchor=south west] (b) at (1.3,0) {\includegraphics[height=1.2cm]{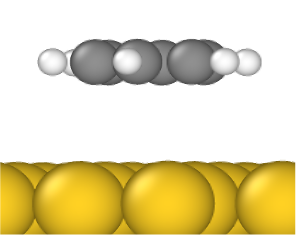}};
  \node[anchor=west] at (a.west |- 0,0.6) {\footnotesize Pt};
  \node[anchor=east] at (b.east |- 0,0.6) {\footnotesize Au};
\end{tikzpicture}} \\
Pt(111) & CH$_{4}$ & RPA$^{a}$ & $-140$ & \citenum{sheldon_adsorption_2021} &  \\
Au(111) & benzene & RPA$^{a}$ & $-640$ & \citenum{garrido_torres_adsorption_2017} &  \\
Cu(111) & CO, H & FN-DMC & $-570$, $-2590$ & \citenum{fanta_resolution_2025} & \\
\hline
\multicolumn{6}{l}{\footnotesize $^{a}$We choose these non-singles-corrected RPA values based on experiments agreeing within 25 meV.\rule{0pt}{2.3ex}} \\
\end{tabular}%
}
\label{tab:dataset}
\end{table*}
}

Despite the enormous number of adsorption calculations that have been done, the number of available high-level benchmark calculations is limited. Our dataset brings together many of these accurate reference calculations.
As comparing to experiment can be challenging, and carries more sources of uncertainty, we focus on theory-to-theory comparisons.
The calculations that constitute the CADS36 dataset are summarized in Table \ref{tab:dataset}.
We include calculations which we assess as reliable reference points for DFT, prioritizing those for which input structures are available, which enables a clear benchmark free of structural effects. 
To assess the reliability of a value, alongside considering the method used, we consider the number of independent methods that verify it. 
Hence, we include only values which either have at least one value from a different (theoretical or experimental) method agreeing with them, or where the method's accuracy has been demonstrated for a closely related system.

We now discuss briefly why we believe each of the reference values meets the criteria outlined in the above paragraph.
The surfaces may be divided into four categories of layered, porous, ionic, and metallic surfaces.
Within the layered surfaces, the adsorption energy ($E_\mathrm{ads}$) for H$_2$O--Graphene comes from FN-DMC, and is supported by a value from periodic CCSD(T) (p-CCSD(T)) that agrees within 20~meV.\cite{brandenburg_physisorption_2019} The $E_\mathrm{ads}$ for CO$_2$--Graphene and H--Graphene come from FN-DMC using a similar setup to the H$_2$O--Graphene number.\cite{della_pia_interaction_2025,dumi_binding_2022} 
The $E_\mathrm{ads}$ of H$_2$O on hexagonal boron nitride (hBN) is FN-DMC and is supported by agreeing values from RPA with \textit{GW} Single Excitations (RPA+GWSE) and from second-order M\o{}ller-Plesset perturbation theory (MP2).\cite{al-hamdani_properties_2017} The $E_\mathrm{ads}$ for H$_2$O on MoS$_2$ and WSe$_2$ are from RPA+RSE,\cite{li_understanding_2023} and we choose these based on the good performance of RPA relative to FN-DMC (within 30 meV) for water adsorption on graphene and hBN, which are also layered surfaces on which water physisorbs.\cite{brandenburg_physisorption_2019,al-hamdani_properties_2017} 
The $E_\mathrm{ads}$ for H$_2$ on sodium-decorated graphene (Graphene+Na),\cite{al-hamdani_unraveling_2023} and for H$_2$O and CH$_3$OH on the Si and Al faces of kaolinite,\cite{zen_toward_2016} all come from FN-DMC, which is supported by the verification on graphene and hBN systems outlined above.
Within the porous systems, the $E_\mathrm{ads}$ for H$_2$ and H$_2$O on carbon nanotubes (CNTs) are from FN-DMC,\cite{al-hamdani_how_2017} using a similar setup to the H$_2$O--Graphene number. 
The $E_\mathrm{ads}$ for H$_2$O, ethene and propane on chabazite are from RPA+GWSE, which is supported by values from MP2 in agreement within 25~meV, as well as validation against CCSD(T) on chabazite clusters.\cite{klimes_efficient_2019} 
In the category of ionic surfaces, the $E_\mathrm{ads}$ for all adsorbates on TiO$_2$ and MgO are from an embedded cluster CCSD(T) approach which has demonstrated excellent agreement within experimental error bars for various systems.\cite{shi_accurate_2025} 
The $E_\mathrm{ads}$ for H$_2$O on NaCl is from a different embedded CCSD(T) correction scheme,\cite{li_how_2008} which is supported by the high accuracy of the embedded CCSD(T) scheme used for the TiO$_2$ and MgO values. 
Lastly, for the metallic surfaces, the $E_\mathrm{ads}$ for CH$_4$--Pt(111) comes from RPA,\cite{sheldon_adsorption_2021} and is supported by an experimental value\cite{tait_n-alkanes_2006} that agrees to within 25~meV. 
The $E_\mathrm{ads}$ for benzene on Au(111) is also from RPA,\cite{garrido_torres_adsorption_2017} and is also supported by an experimental value\cite{liu_quantitative_2015} that agrees with it within 20~meV. 
The $E_\mathrm{ads}$ of CO--Cu(111) comes from FN-DMC\cite{fanta_resolution_2025} and agrees with one experimental value within 10 meV,\cite{hollins_interactions_1979} and with another within 70 meV.\cite{hinch_first-order_1990}
And the final $E_\mathrm{ads}$ value of H--Cu(111) also comes from FN-DMC, agreeing with an experimental value within its $\pm$50 meV statistical error bar after zero-point energy correction.\cite{shustorovich_bond-order_1990} 
Based on this set of data, in the next section we look at what may be learned for DFT from it.

\subsection{Assessment of density functionals}

\begin{sloppypar}
We now evaluate a selection of DFAs over the CADS36 dataset. This evaluation is based on approximately 3,600 single point calculations yielding the adsorption energy of 36 systems with 29 DFAs. 
There is, of course, a countless set of DFAs from which to choose. 
The DFAs that we select are either commonly used or of particular interest for their performance on adsorption. 
For some DFAs, such as those displaying the best accuracy, we compare several dispersion treatments on the same base functional.
The following DFA and dispersion combinations from different rungs of Jacob's ladder have been considered: 
the GGAs PBE,\cite{perdew_generalized_1996} 
RPBE,\cite{hammer_improved_1999} 
PBE-MBDNL,\cite{perdew_generalized_1996,hermann_density_2020} 
PBE-D4,\cite{perdew_generalized_1996,caldeweyher_generally_2019} 
PBE-XDM,\cite{perdew_generalized_1996,price_xdm-corrected_2023} 
PBE-D3(BJ),\cite{perdew_generalized_1996,grimme_effect_2011} 
PBE-D3(0),\cite{perdew_generalized_1996,grimme_consistent_2010} 
PBE-rVV10,\cite{perdew_generalized_1996,peng_rehabilitation_2017} 
PBE-TS,\cite{perdew_generalized_1996,tkatchenko_accurate_2009} 
B86bPBE-XDM,\cite{becke_largegradient_1986,price_xdm-corrected_2023} 
BEEF-vdW,\cite{wellendorff_density_2012,lee_higher-accuracy_2010} 
RPBE-D3(0),\cite{hammer_improved_1999,grimme_consistent_2010} 
revPBE-D3(0),\cite{zhang_comment_1998,grimme_consistent_2010} 
optB86b-vdW,\cite{klimes_van_2011,dion_van_2004} 
and PBEsol-D3(0);\cite{perdew_restoring_2008,grimme_consistent_2010} 
the meta-GGAs LAK,\cite{lebeda_balancing_2024,lebeda_meta-gga_2025}
r$^2$SCAN,\cite{furness_accurate_2020} 
r$^2$SCAN-D4,\cite{furness_accurate_2020,ehlert_r2scan-d4_2021} 
r$^2$SCAN-D3(BJ),\cite{furness_accurate_2020,grimme_effect_2011} 
optMS-rVV10,\cite{kothakonda_toward_2026,sabatini_nonlocal_2013} 
B97M-D3(BJ),\cite{mardirossian_mapping_2015,grimme_effect_2011} 
and MN15-L; \cite{yu_mn15-l_2016}
and the hybrids HSE06-D3(BJ),\cite{krukau_influence_2006,moellmann_dft-d3_2014} 
HSE06-D3(0),\cite{krukau_influence_2006,grimme_consistent_2010} 
HSE06-MBDNL,\cite{krukau_influence_2006,hermann_density_2020} 
HSE06-D4,\cite{krukau_influence_2006,caldeweyher_generally_2019}
B3LYP-D3(0),\cite{becke_densityfunctional_1993,stephens_ab_1994,grimme_consistent_2010} 
PBE0-D3(0),\cite{adamo_toward_1999,grimme_consistent_2010} 
$\omega$B97M-D3(BJ),\cite{mardirossian_b97m-v_2016,najibi_nonlocal_2018} 
$\omega$B97X-D3(BJ),\cite{chai_systematic_2008,najibi_nonlocal_2018} 
B86bPBE-25-XDM,\cite{price_xdm-corrected_2023} 
and B86bPBE-50-XDM.\cite{price_xdm-corrected_2023}
\end{sloppypar}

The structures used are those reported in the corresponding reference for each system, with a few exceptions which we detail in \hyperref[sec:methods]{Methods}. These structures were generally obtained from DFT.
Accordingly, we adopt for each adsorbate--surface combination the definition of adsorption energy which was used in the respective reference work (ignoring DFT-based post-processing steps), and it varies between systems how each component was relaxed (full detail is given in the supplementary material section \siref{S1}). 
The adsorption energies for all systems follow the scheme:
\begin{equation}
    E_\mathrm{ads} = E_\mathrm{adsorbate+surface} - E_\mathrm{surface} - E_\mathrm{adsorbate}^\mathrm{gas}~,
\end{equation}
where $E_\mathrm{adsorbate+surface}$, $E_\mathrm{surface}$ and $E_\mathrm{adsorbate}^\mathrm{gas}$ are the total energies of the adsorbed molecule on the surface, the clean surface, and the adsorbate in the gas phase, respectively.
Our calculations are carried out in FHI-aims\cite{blum_ab_2009,havu_efficient_2009,yu_elsi_2018}  and VASP\cite{kresse_efficient_1996,kresse_efficiency_1996,kresse_ultrasoft_1999} to access a broad set of available DFAs. 
In the supplementary material section \siref{S5} we present tests showing agreement of adsorption energies between FHI-aims and VASP across all systems in CADS36, which for most systems falls within 15~meV.

\begin{figure*}[!htbp]
    \centering
\includegraphics[width=\linewidth]{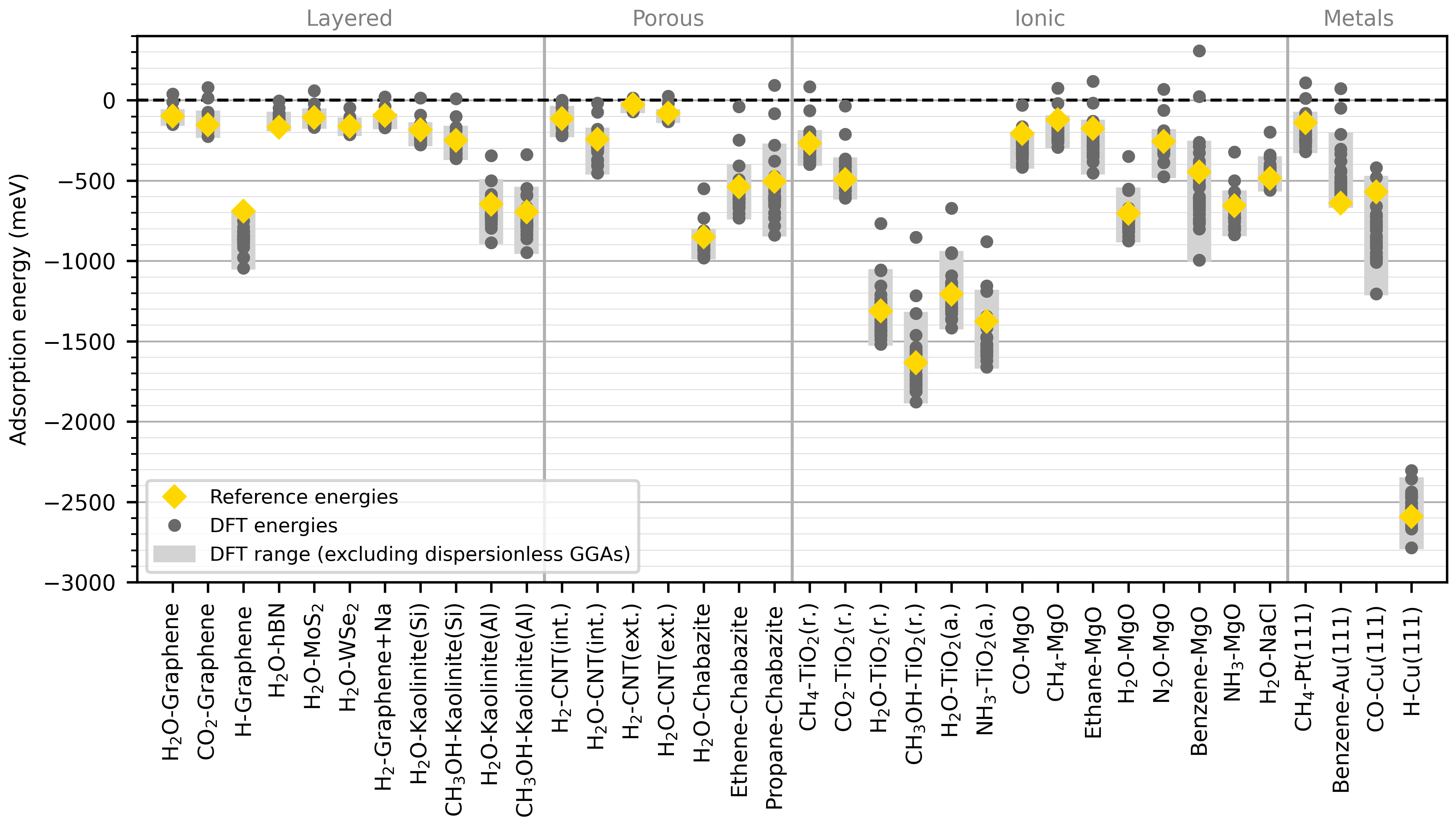}
\caption{Overview of the range of adsorption energies in the dataset, grouped by subcategory. 
The adsorption energies calculated with varying DFAs are plotted together to show the range of adsorption energies obtained with DFT.
}
\label{fig:dataRange}
\end{figure*}

Before discussing the differences between DFAs, an overview of all adsorption energies is given in Fig. \ref{fig:dataRange}. 
In most cases, DFT produces a spread around the high-level reference calculation, with a slight overbinding on average. 
The significant exceptions to this are H--Graphene and CO--Cu(111), where most DFAs overbind, and Benzene--Au(111), where DFAs generally underbind. 
A smaller underbinding is observed for H$_2$O--MoS$_2$ and H$_2$O--NaCl.
The largest spread of DFT predictions is observed for Benzene--MgO, CO--Cu(111) and Propane--Chabazite.

We consider two main features to assess whether a DFA offers a good description of adsorption: firstly the average accuracy, and secondly the resilience to outliers. 
For the former, to achieve a balanced description with respect to the four surface classes, we use the WTMAD-2 metric defined by Grimme and coworkers,\cite{goerigk_look_2017} and normalize it to recover values with physically interpretable units:

\begin{equation}
    \mathrm{WTMAD\text{-}2^{normd.}} =
    \frac{1}{\sum_{i}^{4}\frac{N_i}{N_\mathrm{tot}}\,
    \frac{\overline{|\Delta E|}_\mathrm{tot}}{\overline{|\Delta E|}_{i}}}
    \sum_{i}^{4}\frac{N_i}{N_\mathrm{tot}}\,
    \frac{\overline{|\Delta E|}_\mathrm{tot}}{\overline{|\Delta E|}_{i}}\,
    \mathrm{MAE}_i~,
\end{equation}

where the sum runs over the four subsets, $N_i$ is the number of adsorbate--surface combinations in subset $i$, $N_\mathrm{tot}$ is the number of adsorbate--surface combinations in the entire CADS36 set ($N_\mathrm{tot}=36$), $\overline{|\Delta E|}_\mathrm{tot}$ is the average absolute reference energy in CADS36, $\overline{|\Delta E|}_i$ is the average absolute reference energy in subset $i$, and $\mathrm{MAE}_i$ is the MAE of a given DFA on subset $i$. We refer to this quantity henceforth simply as ``WTMAD''.
In practice, the ranking of DFAs varies somewhat depending on the weighting scheme. The top 3 DFAs are broadly robust with respect to the weighting scheme, however beyond this many DFAs have similar performance and hence their ordering changes.
We discuss this further in the supplementary material section \siref{S2}, where we compare with a simple MAE and alternative weighting schemes.
To assess the average accuracy we also consider the mean absolute percentage error (MAPE).
Secondly, to assess the resilience to outliers, we use the standard deviation of the absolute errors as a simple measure.

\begin{figure}[!htbp]
\centering
\includegraphics[width=3.37in]{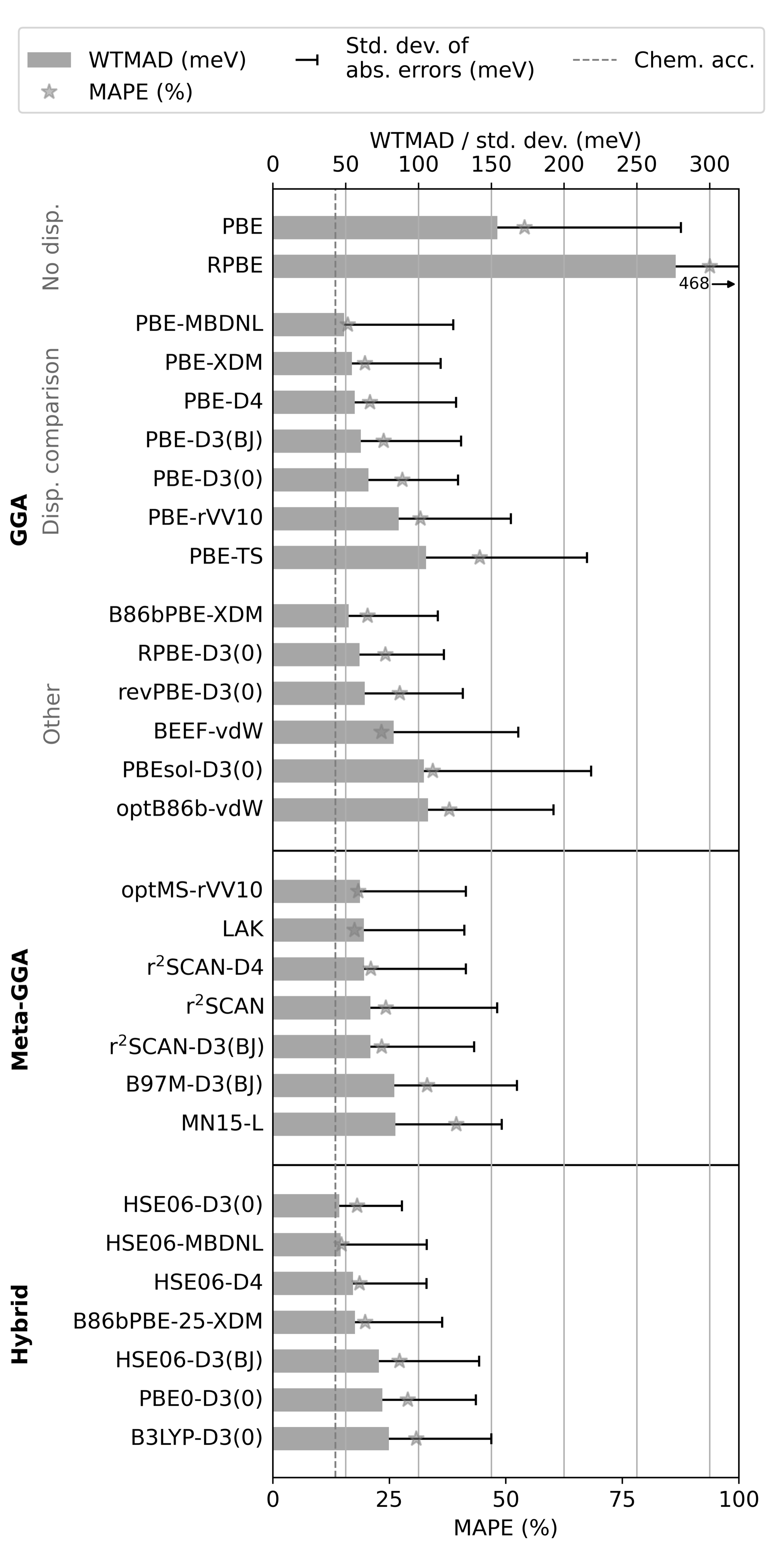}
\caption{Performance of tested DFAs over the CADS36 dataset, sorted by WTMAD within each category.
As a measure of a DFA's reliability, we plot the standard deviation of absolute errors in the form of an error bar on top of the WTMAD.
The category of GGAs is split into three subcategories to enable a comparison of dispersion treatments.
}
\label{fig:bars}
\end{figure}

From the results ordered by WTMAD, shown in Fig. \ref{fig:bars}, a few general observations can be made:
\begin{itemize} %
    \item Many DFAs exhibit a similar accuracy, with a WTMAD in the range of 46 to 80~meV. 
    For comparison, the average magnitude of reference adsorption energies in the dataset is 525~meV. 
    All DFAs possess a large standard deviation in the absolute errors, of at least 44~meV and in fact for most DFAs at least 60~meV, as indicated by the error bars in Fig. \ref{fig:bars}.
    This indicates that even those DFAs with a reasonably low WTMAD produce a high number of predictions with much larger errors. 
    More detail on the number and severity of outlier predictions for each DFA is given in the supplementary material Fig. \siref{S7}.

    \item A suitable treatment of dispersion is essential for adsorption, as the large WTMAD of the two GGAs with no dispersion corrections shows, and as has been shown previously in general\cite{maurer_adsorption_2016,christian_surface_2016} and specifically for several of the systems in CADS36.\cite{al-hamdani_communication_2015,della_pia_interaction_2025,li_understanding_2023,garrido_torres_adsorption_2017}
    Comparison of PBE with different dispersion corrections shows a large effect of the chosen dispersion correction.
    PBE-MBDNL and PBE-XDM are the best among these combinations, followed closely by PBE-D4.
    Somewhat unexpectedly, however, when combined with HSE06, D3(0) achieves slightly higher accuracy than D4, with MBDNL performing similarly to D3(0).
    Out of the three tested meta-GGAs which capture intermediate-range dispersion without a correction, LAK and r$^2$SCAN perform similarly to the meta-GGAs with a dispersion correction, and MN15-L performs worst within the meta-GGAs.

    \item The top 5 DFAs ranked by WTMAD are the screened hybrid combinations HSE06-D3(0) and HSE06-MBDNL, and the GGAs PBE-MBDNL, B86bPBE-XDM and PBE-XDM. As noted above, this ranking depends on the weighting scheme used. HSE06-D3(0) in particular achieves a smaller standard deviation of absolute errors than other DFAs, as well as having the smallest WTMAD.

    \item Achieving chemical accuracy for adsorption remains a challenge with DFT. The best-performing DFA achieves a WTMAD just above the chemical accuracy threshold of 1~kcal/mol (43 meV). Alongside this it must be noted that there is a baseline uncertainty in comparing DFAs on the CADS36 dataset, due to the uncertainty in the reference data (in the range of 2--50 meV based on the error estimates available for some of the systems) and in the DFT calculations (in the range of 0--28 meV based on comparison of values obtained between the FHI-aims and VASP codes in this work). 
    More details on these estimated uncertainties are given in the supplementary material sections \siref{S1} and \siref{S5}.

    \item DFAs tailored towards adsorption do not generally perform better on the CADS36 dataset.
    optMS-rVV10 is the best meta-GGA, however this is by a small margin compared to the other meta-GGAs, and it ranks 10th overall. RPBE-D3(0) achieves an average performance, ranking 9th, and BEEF-vdW performs somewhat poorly, ranking 21st.

    \item The mean signed error (MSE) is negative for most DFAs, i.e., these DFAs are overbinding the adsorbate on the surface on average. 
    We show the MSEs in the supplementary material Fig. \siref{S1}.
    Exceptions are the GGAs without dispersion correction, the adsorption-tailored GGA BEEF-vdW, and r$^2$SCAN without a dispersion correction, which show significant underbinding. 
    PBE-MBDNL and optMS-rVV10 have almost vanishing MSEs.
\end{itemize}

Although the best performer is the screened hybrid HSE06-D3(0), Fig. \ref{fig:bars} also shows that Jacob's ladder is not a good predictor of the performance of DFAs for adsorption. This is in line with findings for transition metal and ionic surface adsorption in previous benchmarks.\cite{mallikarjun_sharada_adsorption_2019,shi_accurate_2025}
If disregarding some methods which appear particularly unsuitable for describing adsorption, such as PBE-TS and PBEsol-D3(0), there is no significant improvement when moving up the hierarchy. 
Remarkably, the third-best DFA overall is a GGA, PBE-MBDNL.
In the category of meta-GGAs, most DFAs perform similarly, but none of them outperform the best GGAs.
optMS-rVV10, which was partially parametrized to describe adsorption via the experimental binding energy of CO on Pt(111),\cite{kothakonda_toward_2026} has effectively the same accuracy as LAK and r$^2$SCAN-D4. 
Even though B97M-D3(BJ) is among the most accurate meta-GGAs for main group thermochemistry and noncovalent interactions, \cite{najibi_nonlocal_2018} it has the second-highest WTMAD for adsorption of all meta-GGAs considered in this work.
The most accurate hybrid functional is HSE06 paired with D3(0) dispersion. 
HSE06-MBDNL achieves effectively the same WTMAD, with a larger standard deviation of absolute errors but a smaller MAPE.
B3LYP-D3(0) and PBE0-D3(0) perform slightly worse than the other tested hybrids. 
We also tested three other hybrid DFAs, B86bPBE-50-XDM, $\mathrm{\omega}$B97X-D3(BJ) and $\mathrm{\omega}$B97M-D3(BJ) (with a high fraction of exact exchange) that in some cases exhibited convergence problems on the metallic systems; these DFAs are discussed in further detail below.

\begin{figure*}[htbp]
\centering
\includegraphics[width=.96\linewidth]{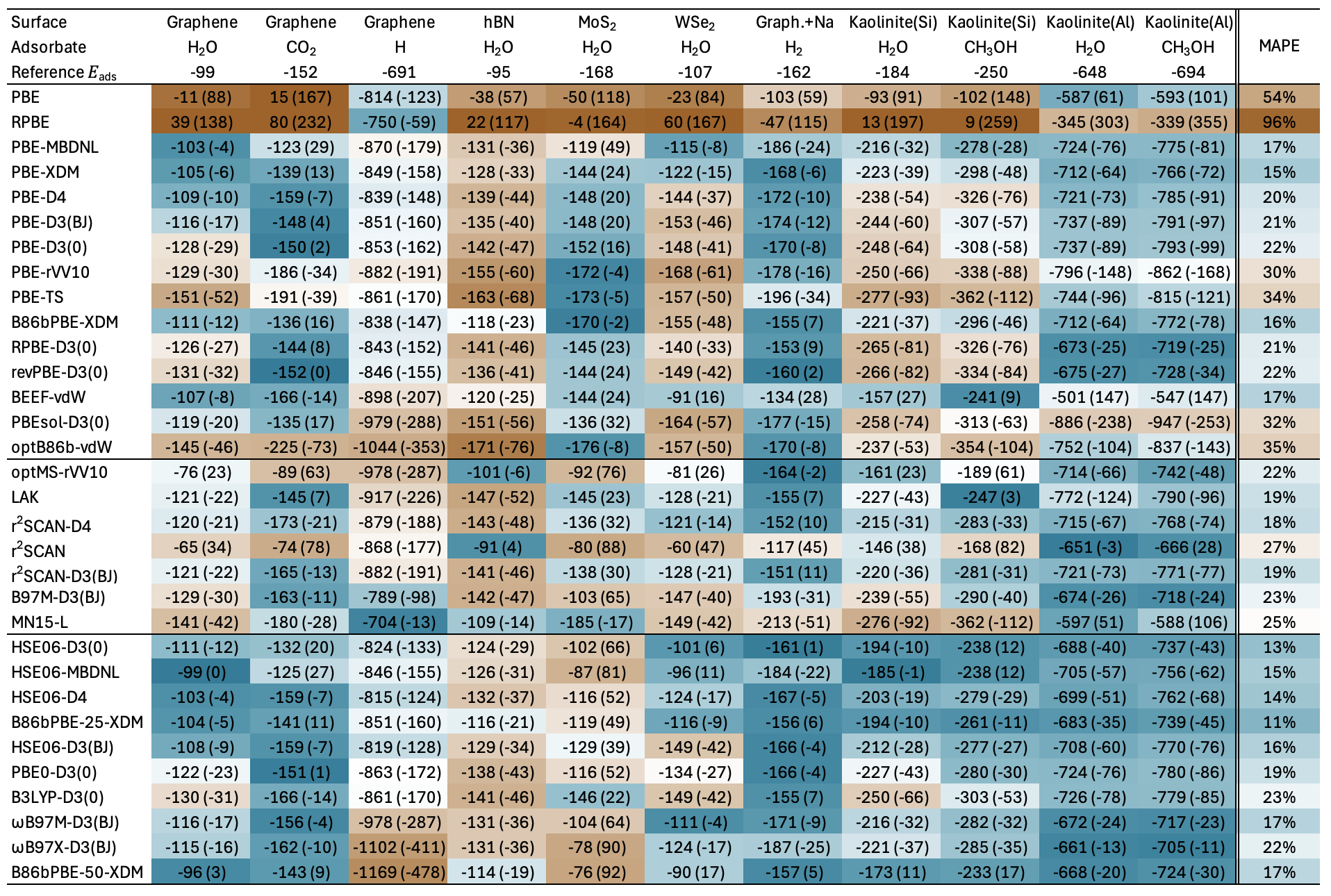}
\caption{Calculated adsorption energies for all adsorbate--surface combinations in the \textbf{layered} category in meV. Deviation from the reference value in meV is given in parentheses. Final column gives MAPE of each DFA for the layered category. Colors are defined based on relative deviations from the reference value: 0\% blue, 25\% white, 100\% and above brown.}
\label{fig:full1}
\end{figure*}

\begin{figure*}[htbp]
\centering
\includegraphics[width=.68\linewidth]{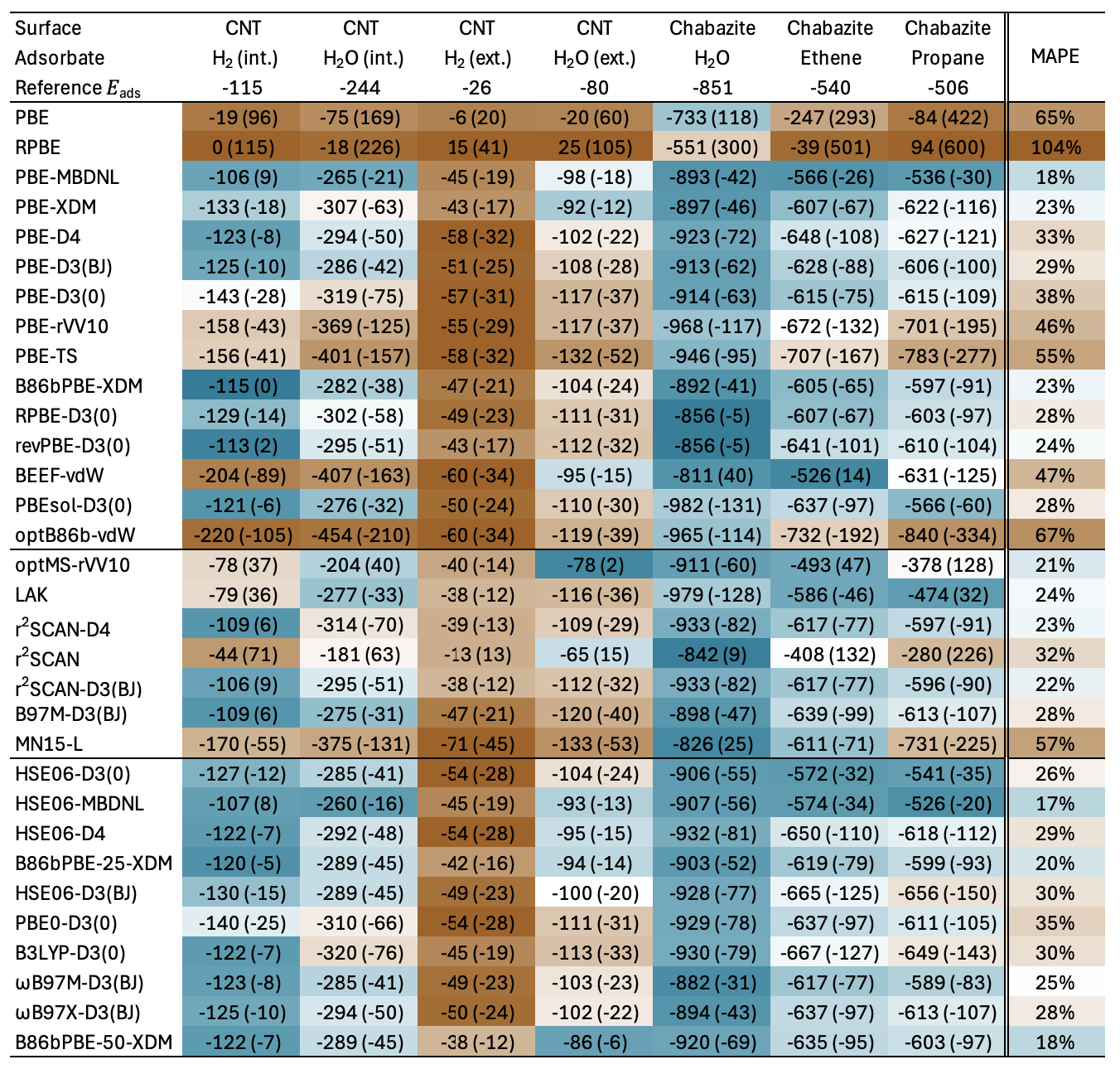}
\caption{Calculated adsorption energies for all adsorbate--surface combinations in the \textbf{porous} category in meV. Deviation from the reference value in meV is given in parentheses. Final column gives MAPE of each DFA for the porous category. Colors are defined based on relative deviations from the reference value: 0\% blue, 25\% white, 100\% and above brown.}
\label{fig:full2}
\end{figure*}

\begin{figure*}[htbp]
\centering
\includegraphics[width=\linewidth]{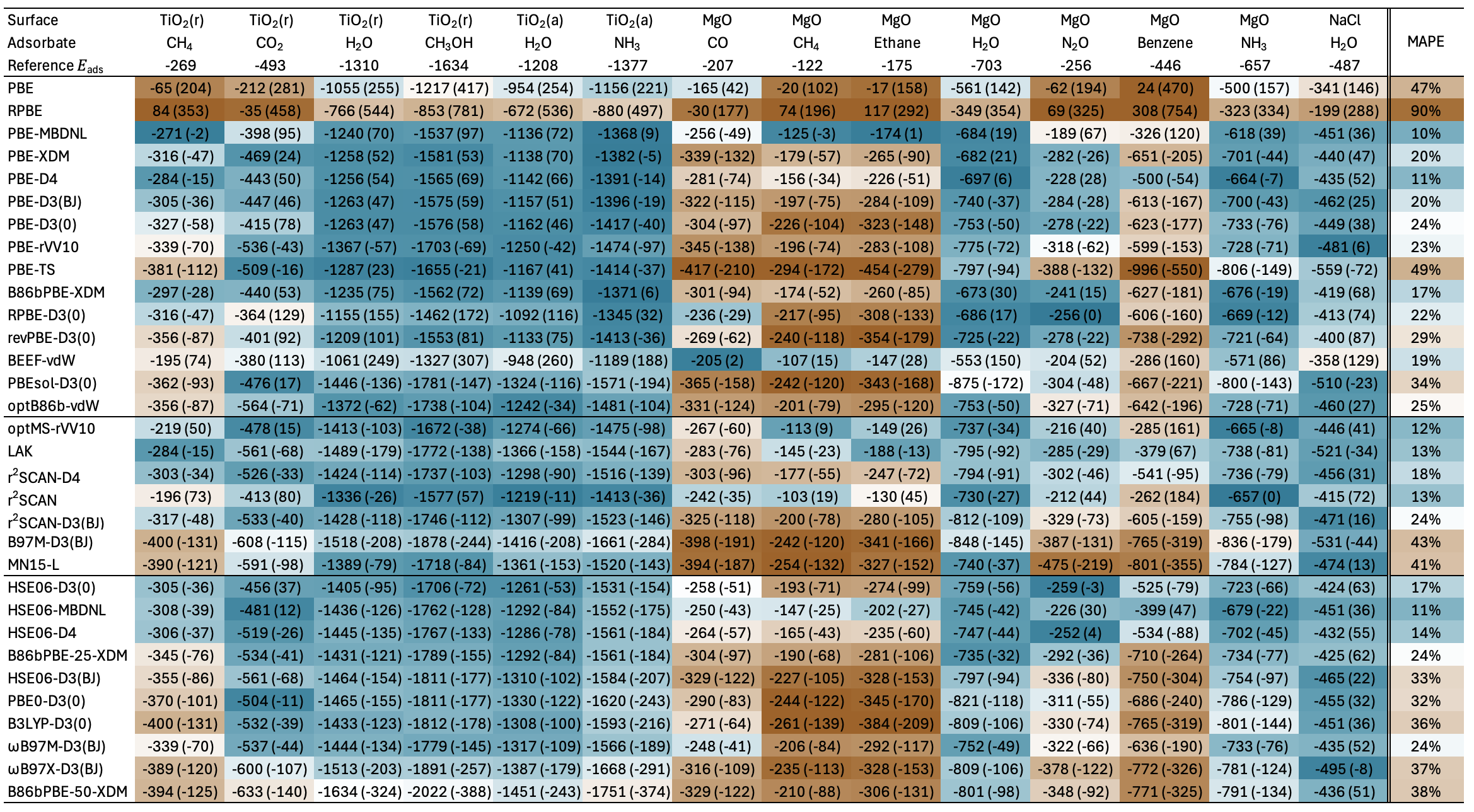}
\caption{Calculated adsorption energies for all adsorbate--surface combinations in the \textbf{ionic} category in meV. Deviation from the reference value in meV is given in parentheses. Final column gives MAPE of each DFA for the ionic category. Colors are defined based on relative deviations from the reference value: 0\% blue, 25\% white, 100\% and above brown.}
\label{fig:full3}
\end{figure*}

\begin{figure*}[htbp]
\centering
\includegraphics[width=.36\linewidth]{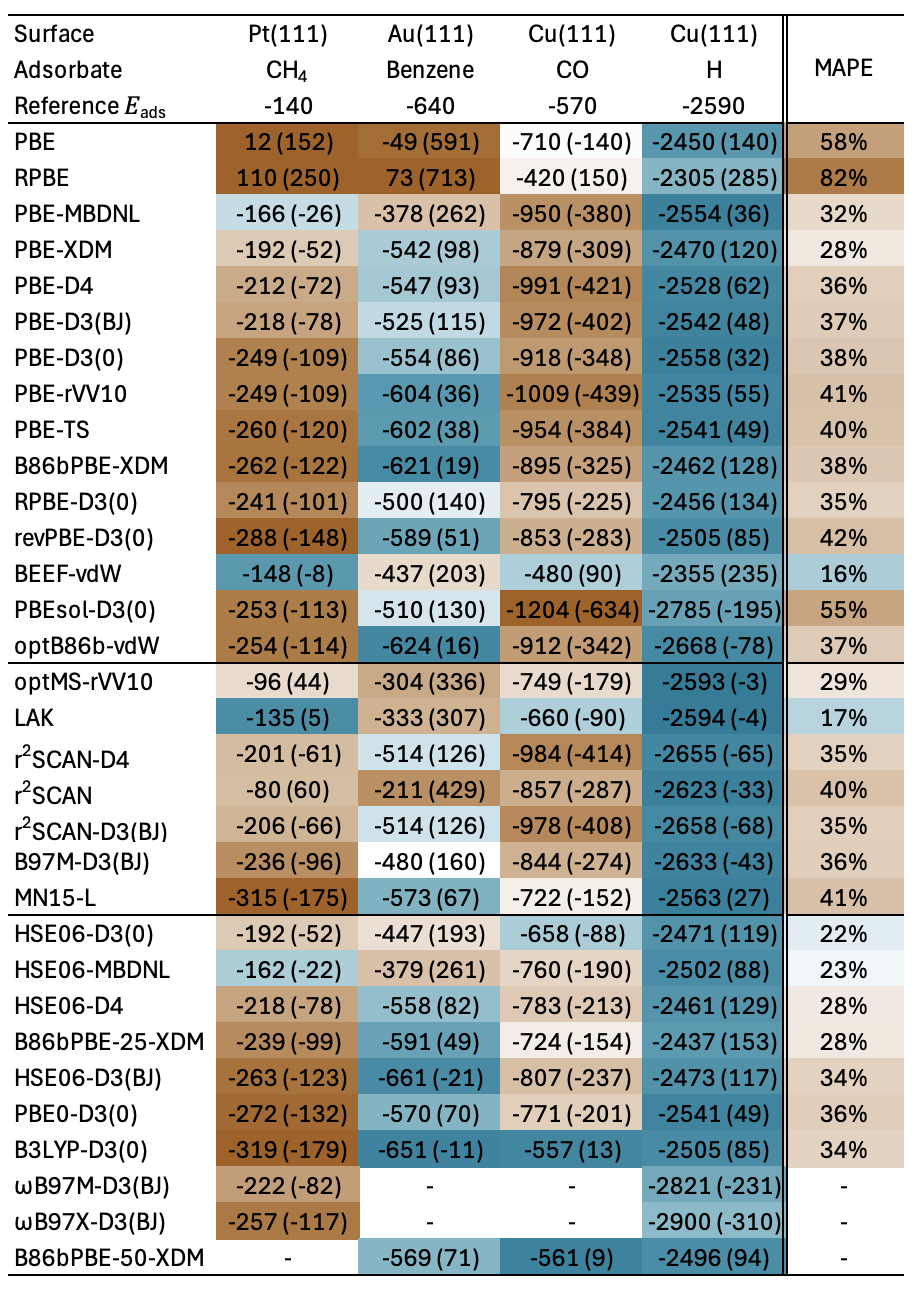}
\caption{Calculated adsorption energies for all adsorbate--surface combinations in the \textbf{metals} category in meV. Deviation from the reference value in meV is given in parentheses. Final column gives MAPE of each DFA for the metals category. Colors are defined based on relative deviations from the reference value: 0\% blue, 25\% white, 100\% and above brown. Missing data is due to convergence issues, detailed in the supplementary material section \siref{S3}.}
\label{fig:full4}
\end{figure*}

Beyond the summary results given above, which DFAs perform best depends sensitively on the specific adsorbate--surface combination. The results for each combination are given in Figs.~\ref{fig:full1}--\ref{fig:full4}. 
While some similar rankings are seen for adsorbate--surface combinations with high similarity, such as H$_2$O and CH$_3$OH on the Al face of kaolinite (Fig.~\ref{fig:full1}) or H$_2$O on rutile and anatase TiO$_2$ (Fig.~\ref{fig:full3}), there are also similar systems with different rankings, for example H$_2$O and CO$_2$ on graphene (Fig.~\ref{fig:full1}) or H$_2$ and H$_2$O internally adsorbed to carbon nanotubes (Fig.~\ref{fig:full2}). 
Hence a DFA's MAE on a given type of surface is not a good predictor of its performance for a specific adsorbate--surface combination. 
This strong variation in the ranking of DFAs is also seen between the four subsets, as shown in the supplementary material Fig. \siref{S5}. 
These observed variations indicate that to obtain reliable DFT results for surfaces or adsorption, one needs specific benchmarks to identify which DFAs describe the system of interest well.

In terms of which adsorption systems are particularly difficult for DFAs to describe, we find that some adsorbate--surface combinations have disproportionately large mean errors across all DFAs tested compared to the magnitude of their reference adsorption energy, indicating that these systems are particularly difficult for DFAs to model accurately. 
Additionally, contrary to expectations, the magnitude of errors is only weakly correlated with the strength of adsorption.
The particularly difficult combinations include CO--Cu(111), Benzene--MgO, H--Graphene, Benzene--Au(111) and Propane--Chabazite. 
Further details on this are given in the supplementary material Figs. \siref{S9} and \siref{S10}.

Figures \ref{fig:full1}--\ref{fig:full4} also include results for B86bPBE-50-XDM, $\mathrm{\omega}$B97X-D3(BJ) and $\mathrm{\omega}$B97M-D3(BJ), for which it was not possible to obtain comparable WTMADs due to partial convergence issues on three systems in the metals subset (details in the supplementary material section \siref{S3}). 
These DFAs are the three tested ones which include a comparatively large fraction of exact exchange globally or in the long range limit. 
From comparison of the MAE on the combined layered, porous and ionic subsets, we observe that these DFAs perform somewhat poorly overall (further details are shown in the supplementary material Fig. \siref{S2}). 
They perform well in some cases on the porous materials subset, however are average on the layered subset and poor on the ionic subset.
$\mathrm{\omega}$B97M-D3(BJ), which achieves impressive performance on main-group chemistry benchmarks,\cite{mardirossian_thirty_2017} 
performs the best out of these three DFAs, but still performs worse than many GGAs and meta-GGAs, at higher cost.

Overall, the results of the benchmark indicate that many DFAs perform reasonably on average but have a large potential for failures on certain systems.
The ordering of DFAs varies strongly between almost all tested adsorption systems,
indicating a need for more high-quality adsorption data for precise conclusions to be drawn.
This variability also indicates the need for surfaces to be routinely included in the design process and assessment of new DFAs.
We discuss further below how the CADS36 dataset can contribute to this process.

\section{Discussion} \label{sec:Discussion}

We now discuss how our findings relate to the context of the existing literature.
Our results support the notion that DFAs that perform well for molecules such as $\omega$B97M-D3(BJ) and B97M-D3(BJ), or for bulk solids such as PBEsol-D3(0), 
are not necessarily superior for surface adsorption.\cite{perdew_restoring_2008,schimka_accurate_2010}
We further find that the tested DFAs that have been developed with adsorption in mind, namely RPBE (or RPBE-D3(0)), BEEF-vdW and optMS-rVV10, offer similar or worse performance compared to other DFAs and are not generally advantageous for adsorption energies. BEEF-vdW does have the best MAPE for the small subcategory of metal surfaces, possibly because it was partly fitted on the CE17 dataset of adsorption energies on transition metals.\cite{wellendorff_density_2012}

The present work also clarifies a mixed previous picture on the importance of dispersion corrections for adsorption. 
A comparison of DFAs for adsorption on carbon nanotubes found that dispersion led to overbinding and dispersionless DFAs performed slightly better.\cite{al-hamdani_how_2017} 
Similarly, an investigation of adsorption on Cu(111) found that dispersionless DFAs did not necessarily underbind adsorbates.\cite{fanta_resolution_2025} 
Another comparison for adsorption of benzene on transition metals did find dispersionless PBE to severely underestimate the adsorption interaction.\cite{garrido_torres_adsorption_2017} 
Our results point towards an explicit treatment of dispersion being strongly advantageous; it leads to a slight general overbinding but reduces mean errors substantially.
Interestingly, however, the meta-GGAs LAK and r$^2$SCAN perform effectively as well as the dispersion-corrected optMS-rVV10 and r$^2$SCAN-D4. Both LAK and r$^2$SCAN are designed to capture intermediate-range dispersion interactions through their exchange-correlation component.\cite{lebeda_meta-gga_2025,furness_accurate_2020}

Our findings have favorable implications for the machine-learned interatomic potentials (MLIPs) community, as PBE combined with MBDNL dispersion is the third-best performer on CADS36, and PBE-D4 performs similarly.
Hence large training sets generated with PBE are offering some of the best accuracy for adsorption on surfaces available with current DFAs.
Unlike MBDNL and XDM which require an electron density to obtain atomic polarizabilities or dipole moments, respectively, D4 can be added post-hoc to PBE energies, as is commonly done for MLIPs. 
The difference in accuracy going from the more commonly used D3 to D4 dispersion is small but appreciable. 
Large training sets generated with r$^2$SCAN likely have similar accuracy for adsorption as PBE datasets when dispersion is added.

Other efforts to benchmark DFAs for adsorption have tended to focus on transition metal surfaces, besides one that focused on ionic surfaces.
A benchmark against a dataset of high-throughput RPA adsorption energies on transition metals found that BEEF-vdW was the best among eight DFAs.\cite{schmidt_benchmark_2018} 
This differs from our conclusions in the present work primarily because we consider diverse types of surfaces, test more DFAs, and for some systems use levels of theory beyond RPA.
A benchmark on the experimental dataset of transition metals, ADS41,\cite{mallikarjun_sharada_adsorption_2019} found no clear Jacob's ladder hierarchy, similar to our results, with the best-performing DFAs from the eight tested being the meta-GGA MS2,\cite{sun_semilocal_2013} BEEF-vdW and the meta-GGA SCAN.\cite{sun_strongly_2015}
A similar transition metal benchmark on the CE39 dataset found BEEF-vdW to be the best among six tested DFAs,\cite{wellendorff_benchmark_2015} although importantly BEEF-vdW was fitted on parts of this dataset. BEEF-vdW and the van der Waals functional optPBE-vdW\cite{klimes_chemical_2009} were some of the best performers in a recent re-evaluation of this dataset alongside density-corrected DFAs.\cite{shi_practical_2026}
Another recent benchmark of adsorption energies on transition metals found BEEF-vdW and the meta-GGA MN15-L\cite{yu_mn15-l_2016} to be the best of eight DFAs.\cite{araujo_adsorption_2022}
Finally, a benchmark for adsorption on ionic surfaces against reference data from theory found again no clear Jacob's ladder hierarchy, with PBE paired with fractionally ionic many-body dispersion (PBE-MBD/FI)\cite{gould_fractionally_2016} and the van der Waals functional rev-vdW-DF2\cite{hamada_van_2014} being the best-performing of seven DFAs tested.\cite{shi_accurate_2025}
The repeated occurrence of BEEF-vdW as a best performer in many of these results is consistent with the good MAPE of BEEF-vdW on the metals subset in our work, and with the fact that it was partly fitted to adsorption energies on metal surfaces.
However, our findings indicate that this fitting does not lead to good extrapolation for non-metallic surfaces.
It is also worth noting that several of the well-performing methods on the present benchmark were not available at the time of the aforementioned benchmarks.
The absence of HSE06 as a top performer in these benchmarks can be attributed to the fact that it was not tested in most of them; in one benchmark on transition metals it showed mid-range performance,\cite{mallikarjun_sharada_adsorption_2019} while in our work HSE06-D3(0) ranks fourth on the metals subset by MAE (see supplementary material Fig. \siref{S6}).

\begin{figure}[!htbp]
\centering
\includegraphics[width=3.37in]{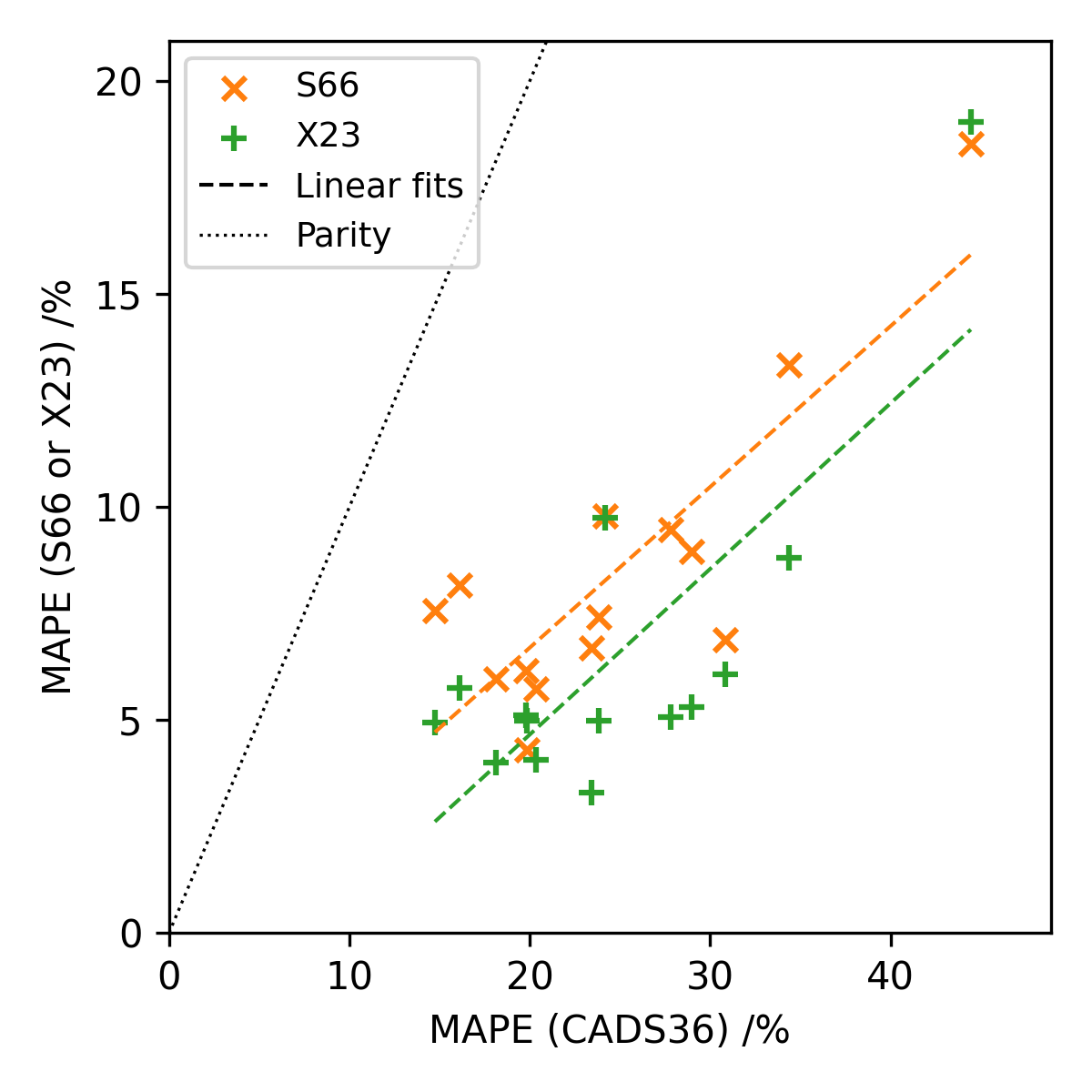}
\caption{
Comparison of errors on CADS36 to two related benchmark datasets for noncovalent interactions. 
Results are given for selected DFAs, where each marker is one DFA. 
Moderate correlation between errors for a given DFA on the different datasets suggests that CADS36 provides complementary information.
The larger errors on CADS36 point towards its interactions being more difficult for DFAs to describe.
The DFAs in this comparison are: PBE-D3(0), PBE-D3(BJ), PBE-MBDNL, PBE-XDM, PBE-TS, B86bPBE-XDM, RPBE-D3(0), PBEsol-D3(0), r$^2$SCAN-D3(BJ), HSE06-D3(0), HSE06-MBDNL, B86bPBE-25-XDM, B3LYP-D3(0) and PBE0-D3(0).
}
\label{fig:datasets-comparison}
\end{figure}

As a benchmark only adds significant value if it probes something qualitatively new, we test this for CADS36 by comparing the performance of DFAs on it with their performance on two commonly used datasets that describe related noncovalent interactions. 
The S66 dataset comprises interaction energies of noncovalently bound gas-phase molecular dimers,\cite{rezac_s66_2011} and the X23 dataset gives the lattice energies of molecular crystals,\cite{reilly_understanding_2013} for which we use recently revised values computed with FN-DMC.\cite{della_pia_how_2024} As such, S66 probes noncovalent interactions in finite systems and X23 in extended periodic ones, and since adsorption combines a molecule with an extended substrate, performance on CADS36 might be expected to follow one or both. 
Fig. \ref{fig:datasets-comparison} plots the MAPEs of selected DFAs on S66 and X23 against their MAPE on CADS36. 
We find only a moderate correlation between the errors on CADS36 and the other two datasets (R$^2$ = 0.69 and 0.61 for S66 and X23, respectively). 
This suggests that CADS36 provides new information that, if taken into account in the design and development of DFAs, may strengthen the ability of future DFAs to describe surfaces and interfaces. 
The second observation that emerges from this comparison is that the relative errors on the CADS36 dataset are on average considerably larger than those on the S66 and X23 datasets, as all points lie below the parity line in Fig. \ref{fig:datasets-comparison}. 
This points towards CADS36 consisting of a more difficult set of systems and interactions for current DFT to describe. 
It should, however, be noted that many dispersion corrections are fitted directly on the S66 dataset, which results in lower average errors on S66. 
The reference data in S66 and X23 may also be considered more consistent as they each come from a single reference method, whereas here we use mixed reference methods of differing reliability.

CADS36 is the first reference dataset, to our knowledge, that covers a diverse range of adsorption systems, however it is clear that it cannot provide a representation of all of surface science. 
This is primarily due to the large cost of generating high quality adsorption data. 
Thus in this work we have attempted to capture some of the diversity of commonly studied surfaces using the reference data that are currently available. 
Within the dataset, some reference numbers are more solid than others, as for some systems multiple techniques are available that point to the same number.
The most solid number in CADS36 is CO--MgO, as there are estimates from cluster CCSD(T), periodic CCSD(T) and FN-DMC, as well as experiment, which agree closely.\cite{shi_many-body_2023}
H$_2$O on graphene and hBN also have several independent theoretical reference methods supporting the value, and the values for all adsorbates on TiO$_2$, MgO, Pt(111), Au(111) and Cu(111) are corroborated by experiments. 
For the remaining systems we rely on validation of the reference method in question on similar systems.
The lowest reference level of theory that we include in CADS36, in order to obtain representation of metal surfaces, is RPA.
All FN-DMC values come with stochastic error bars, however not all reference values in the set have such an uncertainty quantification available; hence we choose here to treat all reference values in a consistent way and not account for the error bar for a subset of reference values.
The general takeaway is that there is a need for more high-quality reference data describing surface adsorption.
This is particularly the case for metal surfaces, where the difficulty of obtaining reference results has led to a scarcity of reliable reference data that is not proportional to their scientific and societal importance. 
Much as large reference datasets for main-group chemistry have enabled powerful developments in DFAs in the past decade,\cite{mardirossian_thirty_2017} the field of DFT stands to benefit greatly from similar data pertaining to surfaces.
In addition, computational reference data with openly accessible structures for transition states on surfaces
would be a desirable addition to this collection.

Within the evaluation of DFAs on the dataset, we have chosen some DFAs for an initial comparison. There are many more methods within DFT that would be interesting to explore once they are more widely available in periodic software. 
For example, non-self-consistent density functionals such as hBEEF-vdW@BEEF-vdW have recently shown promise in describing adsorption energies and surface barrier heights at reasonable cost.\cite{shi_practical_2026} 
It would also be interesting to test recent hybrid DFAs, such as COACH\cite{liang_reaching_2026} and  B22plus,\cite{becke_density-functional_2022} and the machine-learned meta-GGA Skala,\cite{luise_accurate_2026} which have shown promise on general chemistry benchmarks, and the machine-learned functional CIDER26SS which has shown promise for describing the adsorption of CO on Pt(111).\cite{abdallah_machine-learned_2026}

\section{Methods}
\label{sec:methods}

\textbf{Structures.} 
Structures are taken directly from each literature reference to match that used in the reference calculation, except for H$_2$O--NaCl, where we reconstruct the structure as it is not available.
For H$_2$--Graphene+Na and CH$_4$--Pt(111), the gas-phase molecule structures are reconstructed as they had not been provided separately.
As structures are taken directly from each literature reference for clear comparison, the number of slab layers is also chosen to match the corresponding reference for each surface, rather than to replicate experiment. 
All calculations of gas-phase adsorbate energies use a box with a minimum edge length of 20~\AA. 
A vacuum height of at least 20~\AA\ is used in all adsorbed and clean surface calculations, excluding chabazite cases which have three-dimensional periodicity.
Adsorption sites beside the one used in the reference calculation are not considered. 

\textbf{DFA and dispersion choices.} The majority of calculations are carried out in the FHI-aims software package version 250320/250507,\cite{blum_ab_2009,havu_efficient_2009,yu_elsi_2018} chosen due to its efficient evaluation of dense k-point grids and availability of DFAs including dispersion corrections of interest.\cite{blum_ab_2009} 
Additionally, we evaluate the following DFAs in VASP version 6.5.1/6.4.2:\cite{kresse_efficient_1996,kresse_efficiency_1996,kresse_ultrasoft_1999} PBE-rVV10, BEEF-vdW, optB86b-vdW, LAK and optMS-rVV10. 
All D3-type dispersion corrections use the three-body contribution to the dispersion energy which is by default included in FHI-aims. 
The parameters for the D3 dispersion corrections with zero-damping (D3(0))\cite{grimme_consistent_2010} and Becke-Johnson damping (D3(BJ))\cite{grimme_effect_2011} are those obtained from the simple-DFTD3 library,\cite{ehlert_simple_2024} except for B97M-D3(BJ), $\omega$B97X-D3(BJ) and $\omega$B97M-D3(BJ) where these are obtained from reference \citenum{najibi_nonlocal_2018}.
D4 dispersion energies are calculated with the dftd4 4.3.1 package.\cite{caldeweyher_generally_2019}
For PBE-rVV10, we use the nonlocal correlation parameters $b = 6.6$ and $C = 0.0093$ from Ref. \citenum{peng_rehabilitation_2017}.

\textbf{Basis sets.} FHI-aims calculations use the ``tight'' numerical atomic orbital (NAO) basis set, and all VASP calculations use a plane-wave cutoff of 800~eV. 
All FHI-aims calculations include a counterpoise correction, either calculated with PBE or with each DFA depending on the expected magnitude of the basis set superposition error (BSSE), details of which are given in the supplementary material section \siref{S4}.
For the atomic solver within FHI-aims used to generate suitable radial basis functions to accelerate convergence with respect to basis set size, we choose the PBE option where this is not the default, as tests showed that the default of LDA for e.g. $\omega$B97M-D3(BJ) led to poorly converged results disagreeing with other electronic structure codes (this has since been adopted as a default for meta-GGAs from version 250822). 
All VASP calculations use projector-augmented wave (PAW) potentials from the potpaw\_PBE.64 set, and for each element the default recommendation option is chosen.

\textbf{Computational settings.} A minimum k-point grid of 2$\times$2$\times$1 is used for all systems, except for the carbon nanotube cases which have vacuum in two directions and use 4$\times$1$\times$1. Denser grids are used for H--Graphene (6$\times$6$\times$1), H$_2$--Graphene+Na (5$\times$5$\times$1), H$_2$O--MoS$_2$ and H$_2$O--WSe$_2$ (6$\times$6$\times$1), all chabazite cases (2$\times$2$\times$2), all TiO$_2$ cases (3$\times$3$\times$1), CH$_4$--Pt(111) (8$\times$8$\times$1), Benzene--Au(111) (8$\times$8$\times$1), CO--Cu(111) (16$\times$16$\times$1), and H--Cu(111) (8$\times$8$\times$1). All calculations besides the porous category use a dipole correction, and all calculations besides H--Graphene and H--Cu(111) are spin-restricted; this includes H$_2$--Graphene+Na, as spin-polarized tests showed no residual moment. Gaussian-type smearing is used with a broadening of 0.01 eV for nonmetals and 0.05 eV for metals in both FHI-aims and VASP, and with total energies being subsequently extrapolated to zero smearing. Convergence criteria for the self-consistent field (SCF) cycles are chosen as the automatic values (10$^{-6}\times\sqrt{\frac{n_\mathrm{atoms}}{6}}$ electrons) in FHI-aims, and as 10$^{-7}$ eV in VASP.

\textbf{S66 and X23 calculations.} All S66 and X23 calculations use FHI-aims version 250822. The S66 calculations use the ``tight'' basis, and are non-periodic. For X23, the crystals are sampled with $k$-point grids with a density of at least 4\,\AA{} ($k$-point spacing $\leq 0.25$\,\AA$^{-1}$), sample convergence tests for which are given in the supplementary material section \siref{S6}. Gas-phase molecules are in a 22\,\AA{} cubic box. X23 calculations with GGAs and meta-GGAs use the ``tight'' basis, and those with hybrids use the ``intermediate'' basis plus a correction from the PBE ``intermediate'' to ``tight'' difference for each system, similar to the basis set corrections applied to previous X23 calculations.\cite{price_xdm-corrected_2023}

\section{Conclusions}

In this work, we have compiled a curated database of high-quality reference values for adsorption on surfaces. 
Evaluation of 29 DFAs over this dataset has extended the previously patchy picture of DFAs' ability to describe adsorption to a more unified framework. 
A handful of DFAs achieve reasonable accuracy for adsorption, but no DFAs consistently reach high accuracy due to a large number of outlier predictions. 
The best-performing DFAs overall are HSE06-D3(0), HSE06-MBDNL, PBE-MBDNL, B86bPBE-XDM and PBE-XDM.
The favorable performance of PBE with various dispersion corrections is encouraging for the MLIP community.
The results do not overall adhere to Jacob's ladder, indicating a need for a more specific consideration of surfaces in the development of DFAs. 
Based on the variability of DFAs' rankings between adsorbate--surface combinations, further high-quality reference data for adsorption and surfaces is desirable and would benefit the DFT community.

With one of the largest current frontiers of DFT being the description of interfaces, we propose that meaningful progress in this direction will likely require surfaces to be included in the design and assessment of new DFAs. 
This might take the form of studying the chemistry and physics of surfaces in order to derive construction principles for DFAs, as well as routinely including surfaces in assessment workflows, as performance on surfaces is not captured by standard measures for molecular or solid properties. 
Historical efforts towards designing DFAs for surfaces have tended to consider only a single system and experimental reference data, which we find has not improved their general ability to describe diverse surfaces.
The CADS36 dataset provides reference data enabling a clean comparison between computational levels of theory, which may contribute to such efforts in the future. 
The quest to describe real-world interfaces with DFT often involves processes beyond adsorption, for which availability of high quality computational reference data is even more limited.
This work overall highlights the need for diverse systems to be considered in DFT development, as high-accuracy gas-phase datasets do not provide sufficient information for all systems of real-world importance.

\section*{Supplementary Material}
\label{sec:SM}

In the supplementary material we provide further details on the reference data in the CADS36 dataset, further analysis of the DFT benchmark, details on convergence problems on metals with certain hybrid DFAs, details on counterpoise corrections, and convergence tests.

\begin{acknowledgments}
G.K.Y. acknowledges funding from the EPSRC (grant reference EP/W524633/1). T.L. and F.B. acknowledge support from the Alexander von Humboldt Foundation through a Feodor Lynen Research Fellowship. F.B. also acknowledges support from the Isaac Newton Trust through an Early Career Fellowship, and from Churchill College, Cambridge, through a Postdoctoral By-Fellowship. A.M. acknowledges support from the European Union under the “n-AQUA” European Research Council project (grant no. 101071937). This work used the ARCHER2, Cirrus and Young UK National Supercomputing Services via the UK Car–Parrinello Consortium (funded by EPSRC grant reference EP/X035891/1).
\end{acknowledgments}

\section*{Author Declarations}
\label{sec:Author_Declarations}

\subsection*{Conflict of Interest}

The authors have no conflicts to disclose.

\subsection*{Author Contributions}

\textbf{Giaan Kler-Young}: Conceptualization (supporting); Data curation (lead); Formal analysis (lead); Investigation (lead); Methodology (equal); Validation (equal); Visualization (lead); Writing -- original draft (lead); Writing -- review \& editing (equal).
\textbf{Flaviano Della Pia}: Formal analysis (supporting); Investigation (supporting); Writing -- review \& editing (equal).
\textbf{Timo Lebeda}: Formal analysis (supporting); Investigation (supporting); Methodology (supporting); Validation (supporting); Writing -- review \& editing (equal).
\textbf{G\'abor Cs\'anyi}: Conceptualization (equal); Supervision (supporting); Validation (equal); Writing -- review \& editing (equal).
\textbf{Fabian Berger}: Conceptualization (equal); Methodology (equal); Project administration (equal); Supervision (equal); Validation (equal); Writing -- original draft (supporting); Writing -- review \& editing (equal).
\textbf{Angelos Michaelides}: Conceptualization (equal); Funding acquisition (lead); Methodology (equal); Project administration (equal); Resources (lead); Supervision (equal); Validation (equal); Writing -- review \& editing (equal).

\section*{Data Availability}
\label{sec:Data_Availability}

The data that support the findings of this study are available within the article and its supplementary material.
All structures, along with input files for quick evaluation of all adsorption energies on the set within FHI-aims or VASP, are openly available on GitHub at \url{https://github.com/water-ice-group/CADS36}.

\bibliography{references}

\end{document}


\title{Supplementary Material: \\What is the best density functional for adsorption? Assessment on CADS36}

\author{Giaan Kler-Young}
\affiliation{Yusuf Hamied Department of Chemistry, University of Cambridge, Cambridge CB2 1EW, United Kingdom}
\affiliation{Lennard-Jones Centre, University of Cambridge, Trinity Ln, Cambridge, CB2 1TN, United Kingdom}
\author{Flaviano Della Pia}
\affiliation{Group of Characterization of Materials, Departament de Física, Universitat Politècnica de Catalunya, Campus Diagonal Besòs, Av. Eduard Maristany 10–14, 08019 Barcelona, Spain}
\affiliation{Research Center in Multiscale Science and Engineering, Universitat Politècnica de Catalunya, Campus Diagonal Besòs, Av. Eduard Maristany 10–14, 08019 Barcelona, Spain}
\author{Timo Lebeda}
\affiliation{Yusuf Hamied Department of Chemistry, University of Cambridge, Cambridge CB2 1EW, United Kingdom}
\affiliation{Lennard-Jones Centre, University of Cambridge, Trinity Ln, Cambridge, CB2 1TN, United Kingdom}
\author{G\'abor Cs\'anyi}
\email{csanyi@mpip-mainz.mpg.de}
\affiliation{Yusuf Hamied Department of Chemistry, University of Cambridge, Cambridge CB2 1EW, United Kingdom}
\affiliation{Lennard-Jones Centre, University of Cambridge, Trinity Ln, Cambridge, CB2 1TN, United Kingdom}
\affiliation{Max Planck Institute for Polymer Research, Ackermannweg 10, Mainz, Germany}
\author{Fabian Berger}
\email{fb593@cam.ac.uk}
\affiliation{Yusuf Hamied Department of Chemistry, University of Cambridge, Cambridge CB2 1EW, United Kingdom}
\affiliation{Lennard-Jones Centre, University of Cambridge, Trinity Ln, Cambridge, CB2 1TN, United Kingdom}
\affiliation{Max Planck Institute for Polymer Research, Ackermannweg 10, Mainz, Germany}
\author{Angelos Michaelides}
\email{am452@cam.ac.uk}
\affiliation{Yusuf Hamied Department of Chemistry, University of Cambridge, Cambridge CB2 1EW, United Kingdom}
\affiliation{Lennard-Jones Centre, University of Cambridge, Trinity Ln, Cambridge, CB2 1TN, United Kingdom}

\makeatletter\@booleanfalse\titlepage@sw\makeatother %
\maketitle

\addcontentsline{toc}{section}{Supplementary Material}
\addtocontents{toc}{\protect\setcounter{tocdepth}{0}}

\setcounter{figure}{0}
\renewcommand\thefigure{S\arabic{figure}}
\renewcommand\theHfigure{S\arabic{figure}}
\setcounter{table}{0}
\renewcommand\thetable{S\arabic{table}}
\setcounter{section}{0}
\renewcommand\thesection{S\arabic{section}}
\renewcommand\theHsection{S\arabic{section}}

\bigskip
\Large \setstretch{1.4} 
\noindent \textbf{Index}
\medskip

\noindent \ref{sec:Detail_on_data_in_the_CADS36_dataset}\;\,\, \hyperref[sec:Detail_on_data_in_the_CADS36_dataset]{Detail on data in the CADS36 dataset}\\
\ref{sec:Further_analysis_of_DFT_benchmark}\;\,\, \hyperref[sec:Further_analysis_of_DFT_benchmark]{Further analysis of DFT benchmark}\\
\ref{sec:Convergence_of_adsorption_energies_on_metals_with_certain_hybrid_DFAs}\;\,\, \hyperref[sec:Convergence_of_adsorption_energies_on_metals_with_certain_hybrid_DFAs]{Convergence on metals with hybrid DFAs}\\
\ref{sec:Counterpoise_corrections}\;\,\, \hyperref[sec:Counterpoise_corrections]{Counterpoise corrections}\\
\ref{sec:Convergence_tests}\;\,\, \hyperref[sec:Convergence_tests]{Convergence tests}\\
\ref{sec:Additional_convergence_tests}\;\,\, \hyperref[sec:Additional_convergence_tests]{Convergence tests for X23 calculations}

\FloatBarrier
\newpage \section{Detail on data in the CADS36 dataset}
\label{sec:Detail_on_data_in_the_CADS36_dataset}

\normalsize

{\renewcommand{\arraystretch}{0.9}\setlength{\tabcolsep}{3.5pt}\def\TPTrlap#1{#1}\renewcommand{\tn}[1]{\kern0.01em\tnote{#1}\kern0.08em}%
\begin{table}[H]
\small
\begin{threeparttable}
\caption{Compilation of alternative adsorption energy values in the literature for systems in CADS36, from reference theoretical methods or experiments. We include for information some values which are not directly comparable; these are highlighted with footnotes. See corresponding references for details on each method and definitions of all abbreviations. Continued in the next table.}
\begin{tabular}{@{}>{\raggedright\arraybackslash}p{2.05cm} >{\raggedright\arraybackslash}p{1.5cm} >{\raggedright\arraybackslash}p{2.94cm} >{\raggedright\arraybackslash}p{4.387cm} >{\raggedright\arraybackslash}p{4.387cm} >{\raggedright\arraybackslash}p{2.3cm}@{}}
\midrule
Surface & Adsorbate & \begin{tabular}[c]{@{}l@{}}E$\mathrm{_{ads}}$ (meV) \\      in CADS36\end{tabular} & \begin{tabular}[c]{@{}l@{}}E$\mathrm{_{ads}}$ (meV) \\      agreeing within 30 meV\end{tabular} & \begin{tabular}[c]{@{}l@{}}E$\mathrm{_{ads}}$ (meV) \\      not within 30 meV\end{tabular} & Experiments \\
\midrule
\textit{Layered}& \textbf{} & \textbf{} & \textbf{} & \textbf{} & \textbf{} \\
Graphene & H$_2$O & FN-DMC ($-$99$\pm$6)\cite{brandenburg_physisorption_2019} & p-CCSD(T) ($-$87),\cite{brandenburg_physisorption_2019} RPA ($-$82),\cite{brandenburg_physisorption_2019} RPA+GWSE ($-$98),\cite{brandenburg_physisorption_2019} FN-DMC ($-$70$\pm$10)\cite{ma_adsorption_2011} & DFT/CC ($-$130),\cite{rubes_structure_2009} DFT-SAPT ($-$130),\cite{jenness_benchmark_2010} i-CCSD(T) ($-$135)\cite{voloshina_physisorption_2011} & / \\
Graphene & CO$_2$ & FN-DMC ($-$152$\pm$15)\cite{della_pia_interaction_2025} & / & SAPT0 ($-$213)\cite{ehlert_co2_2023} & $-$312$\pm$15,\tn{c}\cite{takeuchi_adsorption_2017} $-$270$\pm$21\tn{c}\cite{smith_desorption_2019} \\
Graphene & H & FN-DMC ($-$691$\pm$19)\cite{dumi_binding_2022} & / & / & / \\
hBN & H$_2$O & FN-DMC ($-$95$\pm$5)\cite{al-hamdani_properties_2017} & LRDMC ($-$107$\pm$7),\cite{al-hamdani_properties_2017} MP2 ($-$110),\cite{al-hamdani_properties_2017} RPA+SOSEX+GWSE ($-$113),\cite{al-hamdani_properties_2017} RPA+GWSE ($-$108),\cite{al-hamdani_properties_2017} RPA ($-$89)\cite{al-hamdani_properties_2017} & / & / \\
MoS$_2$ & H$_2$O & RPA+RSE ($-$168)\cite{li_understanding_2023} & / & / & / \\
WSe$_2$ & H$_2$O & RPA+RSE ($-$107)\cite{li_understanding_2023} & / & / & / \\
Graphene+Na & H$_2$ & FN-DMC ($-$162$\pm$6)\cite{al-hamdani_unraveling_2023} & / & / & / \\
Kaolinite   (Si) & H$_2$O & FN-DMC ($-$184$\pm$23)\cite{zen_toward_2016} & / & / & / \\
Kaolinite   (Si) & CH$_3$OH & FN-DMC ($-$250$\pm$18)\cite{zen_toward_2016} & / & / & / \\
Kaolinite   (Al) & H$_2$O & FN-DMC ($-$648$\pm$18)\cite{zen_toward_2016} & LRDMC ($-$675$\pm$14)\cite{zen_toward_2016} & / & / \\
Kaolinite   (Al) & CH$_3$OH & FN-DMC ($-$694$\pm$18)\cite{zen_toward_2016} & LRDMC ($-$701$\pm$13)\cite{zen_toward_2016} & / & / \\
\midrule
\textit{Porous} &  &  &  &  &  \\
CNT (in) & H$_2$ & FN-DMC ($-$115$\pm$11)\cite{al-hamdani_how_2017} & / & / & / \\
CNT (in) & H$_2$O & FN-DMC ($-$244$\pm$17)\cite{al-hamdani_how_2017} & DF-LCCSD(T) ($-$262),\tn{a}\cite{lei_curvature-dependent_2016} MP2 ($-$235, $-$257)\tn{a}\cite{lei_curvature-dependent_2016} & DF-LCCSD(T) ($-$279)\tn{a}\cite{lei_curvature-dependent_2016} & / \\
CNT (out) & H$_2$ & FN-DMC ($-$26$\pm$10)\cite{al-hamdani_how_2017} & / & / & / \\
CNT (out) & H$_2$O & FN-DMC ($-$80$\pm$19)\cite{al-hamdani_how_2017} & DF-LCCSD(T) ($-$103),\tn{a}\cite{lei_curvature-dependent_2016} MP2 ($-$87)\tn{a} \cite{lei_curvature-dependent_2016} & DF-LCCSD(T) ($-$128),\tn{a}\cite{lei_curvature-dependent_2016} MP2 ($-$117)\tn{a}\cite{lei_curvature-dependent_2016} & / \\
Chabazite & H$_2$O & RPA+GWSE ($-$851)\cite{klimes_efficient_2019} & MP2 ($-$857),\cite{klimes_efficient_2019} RPA+RSE ($-$858)\cite{klimes_efficient_2019} & RPA ($-$792)\cite{klimes_efficient_2019} & / \\
Chabazite & ethene & RPA+GWSE ($-$540)\cite{klimes_efficient_2019} & MP2 ($-$562),\cite{klimes_efficient_2019} RPA+RSE ($-$535)\cite{klimes_efficient_2019} & RPA ($-$486)\cite{klimes_efficient_2019} & / \\
Chabazite & propane & RPA+GWSE ($-$506)\cite{klimes_efficient_2019} & MP2 ($-$493),\cite{klimes_efficient_2019} RPA+RSE ($-$509)\cite{klimes_efficient_2019} & RPA ($-$448),\cite{klimes_efficient_2019} RPA ($-$362),\cite{goltl_van_2012} MP2 ($-$575),\cite{goltl_van_2012} MP2:PBE+D ($-$457)\cite{piccini_accurate_2015} & $-$454\tn{b}\cite{piccini_accurate_2015} \\
\midrule
\end{tabular}
  \begin{tablenotes}\footnotesize
    \item[a] Adsorbate at different orientations.
    \item[b] Ref. \citenum{klimes_efficient_2019} which we use in CADS36 probes different adsorption site to this value, and uses chabazite with a slightly different Si/Al ratio.
    \item[c] Measured on supported graphene rather than free-standing graphene; also not directly comparable due to ZPE and/or thermal effects which have not been removed.
  \end{tablenotes}
\label{tab:compilation}
\end{threeparttable}
\end{table}
}

{\renewcommand{\arraystretch}{0.9}\setlength{\tabcolsep}{3.5pt}\def\TPTrlap#1{#1}\renewcommand{\tn}[1]{\kern0.01em\tnote{#1}\kern0.08em}%
\begin{table}[H]
\small
\begin{threeparttable}
\caption{Table \ref{tab:compilation} continued.}
\begin{tabular}{@{}>{\raggedright\arraybackslash}p{2.05cm} >{\raggedright\arraybackslash}p{1.5cm} >{\raggedright\arraybackslash}p{2.94cm} >{\raggedright\arraybackslash}p{4.387cm} >{\raggedright\arraybackslash}p{4.387cm} >{\raggedright\arraybackslash}p{2.3cm}@{}}
\midrule
Surface & Adsorbate & \begin{tabular}[c]{@{}l@{}}E$\mathrm{_{ads}}$ (meV) \\      in CADS36\end{tabular} & \begin{tabular}[c]{@{}l@{}}E$\mathrm{_{ads}}$ (meV) \\      agreeing within 30 meV\end{tabular} & \begin{tabular}[c]{@{}l@{}}E$\mathrm{_{ads}}$ (meV) \\      not within 30 meV\end{tabular} & Experiments \\
\midrule
\textit{Ionic} &  &  &  &  &  \\
NaCl & H$_2$O & embd. $\delta$CCSD(T) ($-$487)\cite{li_how_2008} & / & MP2 ($-$420),\tn{d}\cite{klimes_singles_2015} RPA ($-$383),\tn{d}\cite{klimes_singles_2015} RPA+RSE ($-$430),\tn{d}\cite{klimes_singles_2015} RPA+GWSE ($-$410)\tn{d}\cite{klimes_singles_2015} & $-$653\tn{d,e}\cite{bruch_helium_1995} \\
TiO$_2$ (r.) & CH$_4$ & embd. $\delta$CCSD(T) ($-$269$\pm$2)\cite{shi_accurate_2025} & embd. $\delta$CCSD(T) ($-$247$\pm$29)\tn{f}\cite{shi_accurate_2025} & CCSD(T) ($-$408)\tn{f}\cite{kubas_surface_2016} & $-$249$\pm$34\tn{e}\cite{shi_accurate_2025} \\
TiO$_2$ (r.) & CO$_2$ & embd. $\delta$CCSD(T) ($-$493$\pm$7)\cite{shi_accurate_2025} & / & embd. $\delta$CCSD(T) ($-$442$\pm$31),\tn{f}\cite{shi_accurate_2025} CCSD(T) ($-$542)\tn{f}\cite{kubas_surface_2016} & $-$493$\pm$62\tn{e}\cite{shi_accurate_2025} \\
TiO$_2$ (r.) & H$_2$O & embd. $\delta$CCSD(T) ($-$1310$\pm$33)\cite{shi_accurate_2025} & / & embd. $\delta$CCSD(T) ($-$1072$\pm$57),\tn{f}\cite{shi_accurate_2025} MP2 ($-$1492),\tn{f}\cite{stefanovich_ab_1999} DLPNO-CCSD(T) ($-$984),\tn{f}\cite{kubas_surface_2016} LNO-CCSD(T) ($-$964),\tn{f}\cite{ye_ab_2024} CCSD ($-$1390)\tn{f}\cite{schafer_local_2021} & $-$917$\pm$111\tn{e}\cite{shi_accurate_2025} \\
TiO$_2$ (r.) & CH$_3$OH & embd. $\delta$CCSD(T) ($-$1634$\pm$37)\cite{shi_accurate_2025} & / & embd. $\delta$CCSD(T) ($-$1332$\pm$76),\tn{f}\cite{shi_accurate_2025} DLPNO-CCSD(T) ($-$1106)\tn{f}\cite{kubas_surface_2016} & $-$1197$\pm$130\tn{e}\cite{shi_accurate_2025} \\
TiO$_2$ (a.) & H$_2$O & embd. $\delta$CCSD(T) ($-$1208$\pm$16)\cite{shi_accurate_2025} & / & embd. $\delta$CCSD(T) ($-$983$\pm$48),\tn{f}\cite{shi_accurate_2025} DLPNO-CCSD(T) ($-$1170)\tn{f}\cite{petersen_water_2020} & $-$786$\pm$90\tn{e}\cite{shi_accurate_2025} \\
TiO$_2$ (a.) & NH$_3$ & embd. $\delta$CCSD(T) ($-$1377$\pm$18)\cite{shi_accurate_2025} & / & embd. $\delta$CCSD(T) ($-$1165$\pm$41)\tn{f}\cite{shi_accurate_2025} & $-$1180$\pm$182\tn{e}\cite{shi_accurate_2025} \\
MgO & CO & embd. $\delta$CCSD(T) ($-$207$\pm$4)\cite{shi_accurate_2025} & embd. $\delta$CCSD(T) ($-$198$\pm$20),\tn{f}\cite{shi_accurate_2025} LNO-CCSD(T) ($-$207),\tn{f}\cite{ye_adsorption_2024} embd. LNO-CCSD(T) ($-$199),\tn{f}\cite{shi_many-body_2023} p-CCSD(T) ($-$193$\pm$24),\tn{f}\cite{shi_many-body_2023} FN-DMC ($-$188$\pm$26),\tn{f}\cite{shi_many-body_2023} p-LMP2+$\delta$CCSD(T) ($-$230)\tn{f}\cite{alessio_chemically_2019} & RPA ($-$98),\cite{shi_accurate_2025} RPA+RSE ($-$294),\cite{shi_accurate_2025} RPA ($-$72),\tn{f}\cite{bajdich_surface_2015} RPA+RSE ($-$310),\tn{f}\cite{bajdich_surface_2015} CCSD ($-$398)\tn{f}\cite{mitra_periodic_2022} & $-$176$\pm$21\tn{e}\cite{shi_accurate_2025} \\
MgO & CH$_4$ & embd. $\delta$CCSD(T) ($-$122$\pm$2)\cite{shi_accurate_2025} & embd. $\delta$CCSD(T) ($-$120$\pm$19),\tn{f}\cite{shi_accurate_2025} MP2+$\delta$CCSD(T) ($-$134),\tn{f}\cite{boese_accurate_2016} RPA+RSE ($-$141),\cite{shi_accurate_2025} RPA ($-$96)\cite{shi_accurate_2025} & / & $-$115$\pm$19\tn{e}\cite{shi_accurate_2025} \\
MgO & ethane & embd. $\delta$CCSD(T) ($-$175$\pm$4)\cite{shi_accurate_2025} & embd. $\delta$CCSD(T) ($-$174$\pm$34),\tn{f}\cite{shi_accurate_2025} MP2+$\delta$CCSD(T) ($-$196),\tn{f}\cite{boese_accurate_2016} RPA+RSE ($-$200)\cite{shi_accurate_2025} & RPA ($-$137)\cite{shi_accurate_2025} & $-$221$\pm$30\tn{e}\cite{shi_accurate_2025} \\
MgO & H$_2$O & embd. $\delta$CCSD(T) ($-$703$\pm$4)\cite{shi_accurate_2025} & RPA+RSE ($-$689)\cite{shi_accurate_2025} & embd. $\delta$CCSD(T) ($-$588$\pm$73),\tn{f}\cite{shi_accurate_2025} RPA ($-$614),\cite{shi_accurate_2025} p-LMP2+$\delta$CCSD(T) ($-$574),\tn{f}\cite{alessio_chemically_2019} FN-DMC ($-$480),\tn{f}\cite{karalti_adsorption_2012} RPA+RSE ($-$608),\tn{f}\cite{bajdich_surface_2015} RPA ($-$492)\tn{f}\cite{bajdich_surface_2015} & $-$520$\pm$121\tn{e}\cite{shi_accurate_2025} \\
MgO & N$_2$O & embd. $\delta$CCSD(T) ($-$256$\pm$3)\cite{shi_accurate_2025} & embd. $\delta$CCSD(T) ($-$253$\pm$20),\tn{f}\cite{shi_accurate_2025} RPA+RSE ($-$269)\cite{shi_accurate_2025} & RPA ($-$204)\cite{shi_accurate_2025} & $-$239$\pm$31\tn{e}\cite{shi_accurate_2025} \\
MgO & benzene & embd. $\delta$CCSD(T) ($-$446$\pm$9)\cite{shi_accurate_2025} & embd. $\delta$CCSD(T) ($-$420$\pm$100)\tn{f}\cite{shi_accurate_2025} & / & $-$481$\pm$72\tn{e}\cite{shi_accurate_2025} \\
MgO & NH$_3$ & embd. $\delta$CCSD(T) ($-$657$\pm$9)\cite{shi_accurate_2025} & RPA ($-$630)\cite{shi_accurate_2025} & embd. $\delta$CCSD(T) ($-$568$\pm$53),\tn{f}\cite{shi_accurate_2025} RPA+RSE ($-$698),\cite{shi_accurate_2025} PCT ($-$608)\tn{f}\cite{allouche_vibrational_1995} & $-$613$\pm$65\tn{e}\cite{shi_accurate_2025} \\
\midrule
\textit{Metals} &  &  &  &  &  \\
Pt(111) & CH$_4$ & RPA ($-$140)\cite{sheldon_adsorption_2021} & RPA ($-$133)\tn{d}\cite{sheldon_adsorption_2021} & / & $-$163$\pm$17\cite{tait_n-alkanes_2006,sheldon_adsorption_2021} \\
Au(111) & benzene & RPA ($-$640)\cite{garrido_torres_adsorption_2017} & / & / & $-$650$\pm$30\tn{e}\cite{liu_quantitative_2015} \\
Cu(111) & CO & FN-DMC ($-$570$\pm$50)\cite{fanta_resolution_2025} & / & FN-DMC ($-$650$\pm$40),\cite{hsing_quantum_2019} RPA@PBE ($-$350$\pm$10),\tn{d}\cite{ren_exploring_2009} RPA@PBE0 ($-$370$\pm$20),\tn{d}\cite{ren_exploring_2009} RPA ($-$420),\cite{schimka_accurate_2010} RPA ($-$420),\tn{d}\cite{harl_accurate_2009} RPA ($-$250),\tn{d}\cite{schmidt_benchmark_2018} embd. MRSDCI ($-$490)\tn{d}\cite{sharifzadeh_embedded_2008} & $-$508,\tn{e}\cite{hinch_first-order_1990} $-$570\tn{e}\cite{hollins_interactions_1979} \\ %
Cu(111) & H & FN-DMC ($-$2590$\pm$50)\cite{fanta_resolution_2025} & / & / & $-$2430\tn{e}\cite{shustorovich_bond-order_1990} \\
\midrule
\end{tabular}
  \begin{tablenotes}\footnotesize
    \item[d] Not directly comparable due to different coverage.
    \item[e] Not directly comparable due to ZPE and/or thermal effects which have not been removed; where these experiments are used to corroborate numbers in CADS36 it is because there is a separate correction for ZPE and/or thermal effects available for the theoretical value.
    \item[f] Relaxed adsorption energy, including the energy for the adsorbate and surface to relax to their equilibrium geometries ($E_\mathrm{rlx}$). CADS36 uses the static interaction energy, as $E_\mathrm{rlx}$ is based on DFT.
  \end{tablenotes}
\end{threeparttable}
\end{table}
}

{\renewcommand{\arraystretch}{0.9}
\begin{table}[H]
\centering
\begin{threeparttable}
\caption{Summary of how the adsorption energies used in CADS36 were defined in each literature reference, and hence in this work, as we use identical structures. For full details see each reference.}
\label{tab:relaxations}
\begin{tabular}{l>{\raggedright\arraybackslash}p{2.6cm}c>{\raggedright\arraybackslash}p{3.5cm}>{\raggedright\arraybackslash}p{3.5cm}>{\raggedright\arraybackslash}p{3.5cm}}
\midrule
Surface & Adsorbates & Ref. & \multicolumn{3}{c}{E$\mathrm{_{ads}}$ definition of structures} \\
\cmidrule(lr){4-6}
 & & & Adsorbate + surface & Surface\tnote{a} & Adsorbate\tnote{a} \\
\midrule
\textit{Layered} &  &  &  &  &  \\
Graphene & H$_2$O & \citenum{brandenburg_physisorption_2019} & Part-relaxed (PBE, what frozen n.s., then DMC height scan) & Rigid (as in ads'd struc.) & Rigid (as in ads'd struc.) \\
Graphene & CO$_2$ & \citenum{della_pia_interaction_2025} & Part-relaxed (adsorbate relaxed with PBE-D3 on fixed graphene) & Rigid (frozen sheet from prior work) & Rigid (as in ads'd struc.) \\
Graphene & H & \citenum{dumi_binding_2022} & Relaxed (PBE-D3) & Relaxed (PBE-D3) & Single atom \\
hBN & H$_2$O & \citenum{al-hamdani_properties_2017} & Part-relaxed (adsorbate relaxed with optB86b-vdW on fixed hBN, then DMC height scan) & Rigid (frozen sheet from prior work with expt. lattice param.) & Rigid (as in ads'd struc.) \\
MoS$_2$ & H$_2$O & \citenum{li_understanding_2023} & Relaxed (SCAN) & rev-vdW-DF2 lattice, relaxation n.s.\tnote{b} & n.s.\tnote{b} \\
WSe$_2$ & H$_2$O & \citenum{li_understanding_2023} & Relaxed (SCAN) & PBE lattice; relaxation n.s.\tnote{b} & n.s.\tnote{b} \\
Graphene+Na & H$_2$ & \citenum{al-hamdani_unraveling_2023} & Relaxed (PBE-D3) & Relaxed (PBE-D3) & Relaxed (PBE-D3) \\
Kaolinite (Si, Al) & H$_2$O, CH$_3$OH & \citenum{zen_toward_2016} & Relaxed (PBE-D3) & Rigid (as in ads'd struc.) & Rigid (as in ads'd struc.) \\
\midrule
\textit{Porous} &  &  &  &  &  \\
CNT (in, out) & H$_2$, H$_2$O & \citenum{al-hamdani_how_2017} & Relaxed (vdW-DF2) & Rigid (as in ads'd struc.) & Rigid (as in ads'd struc.) \\
Chabazite & H$_2$O, ethene, propane & \citenum{klimes_efficient_2019} & Part-relaxed (adsorbate relaxed with optB88-vdW in fixed chabazite) & Rigid (chabazite framework from CH$_4$ complex) & Rigid (as in ads'd struc.) \\
\midrule
\textit{Ionic} &  &  &  &  &  \\
NaCl & H$_2$O & \citenum{li_how_2008} & Part-relaxed (adsorbate relaxed with PBE on fixed slab) & Rigid (bulk-truncated slab)\tnote{c} & n.s.\tnote{b} \\
TiO$_2$ (r.) & CH$_4$, CO$_2$, H$_2$O, CH$_3$OH & \citenum{shi_accurate_2025} & Relaxed (revPBE-D4)\tnote{d} & Rigid (as in ads'd struc.) & Rigid (as in ads'd struc.) \\
TiO$_2$ (a.) & H$_2$O, NH$_3$ & \citenum{shi_accurate_2025} & Relaxed (revPBE-D4)\tnote{d} & Rigid (as in ads'd struc.) & Rigid (as in ads'd struc.) \\
MgO & CO, CH$_4$, ethane, H$_2$O, N$_2$O, benzene, NH$_3$ & \citenum{shi_accurate_2025} & Relaxed (revPBE-D4)\tnote{d} & Rigid (as in ads'd struc.) & Rigid (as in ads'd struc.) \\
\midrule
\textit{Metals} &  &  &  &  &  \\
Pt(111) & CH$_4$ & \citenum{sheldon_adsorption_2021} & Relaxed (PBE-MBD@rsSCS) & Relaxed (PBE-MBD@rsSCS) & Relaxed (PBE-MBD@rsSCS) \\
Au(111) & benzene & \citenum{garrido_torres_adsorption_2017} & Part-relaxed (PBE, then RPA height scan) & n.s.\tnote{b} & n.s.\tnote{b} \\
Cu(111) & CO, H & \citenum{fanta_resolution_2025} & Relaxed (PBE) & n.s.\tnote{b} & n.s.\tnote{b}\;/single atom \\
\midrule
\end{tabular}
\begin{tablenotes}\footnotesize
\item[a] ``as in ads'd struc.'': the surface or adsorbate is kept at its geometry in the adsorbate--surface complex and not relaxed separately.
\item[b] Not stated explicitly in reference.
\item[c] We choose the static slab result from this reference, as the relaxed E$_\mathrm{ads}$ ($-$517~meV) comes from a DFT-based correction.
\item[d] We use the E$_\mathrm{int}$ from this reference, as the relaxation energies forming ``E$\mathrm{_{ads}}$'' there were from DFT-based corrections.
\end{tablenotes}
\end{threeparttable}
\end{table}
}

\section{Further analysis of DFT benchmark}
\label{sec:Further_analysis_of_DFT_benchmark}

\begin{figure}[H]
\centering
\includegraphics[width=0.95\linewidth]{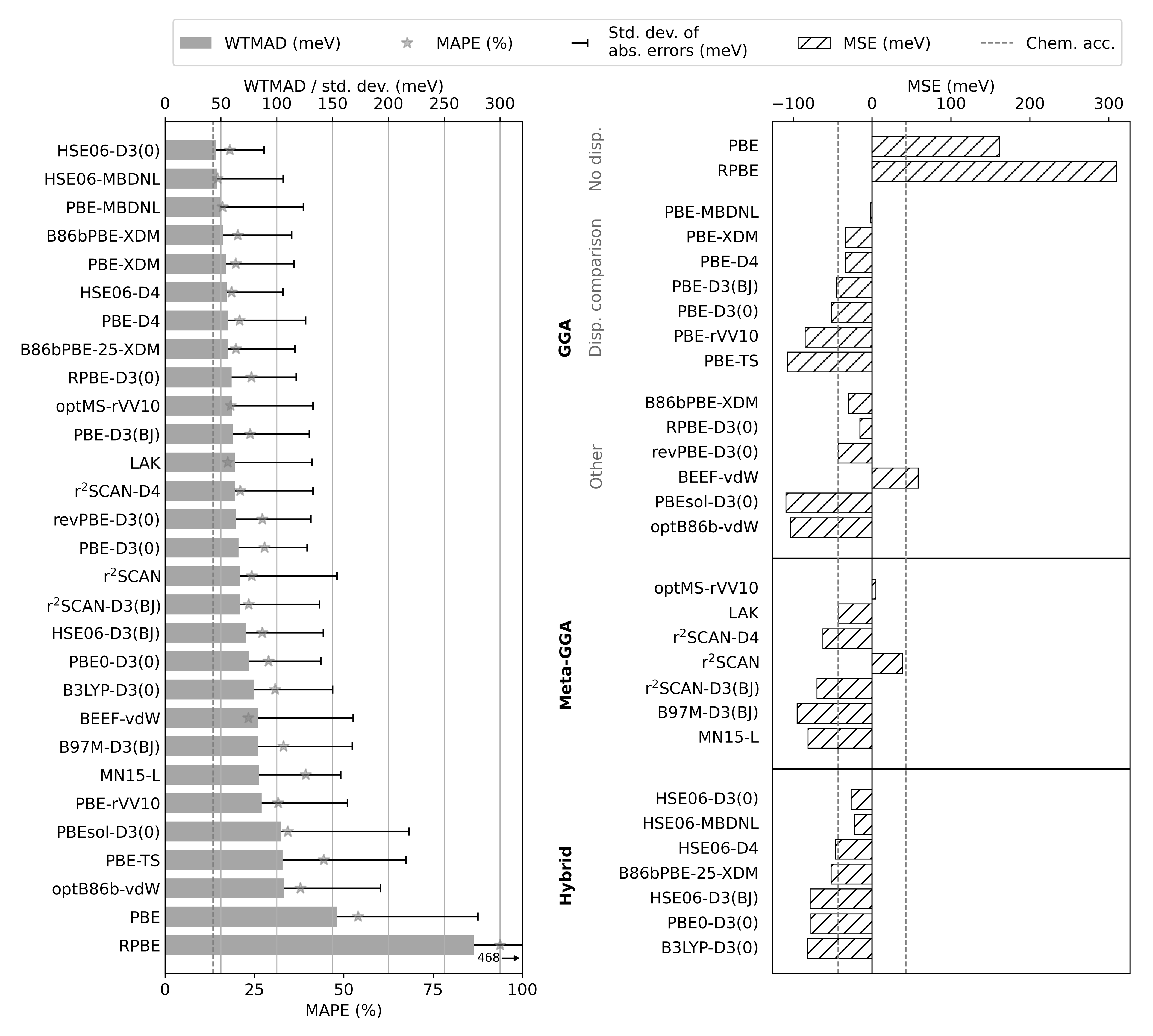}
\caption{Further overall statistics from the benchmark. (Left) Figure 2 with DFAs ranked without separation into subcategories. (Right) MSE on CADS36 for all DFAs tested.}
\label{fig:bars-rank-n-mse}
\end{figure}

\begin{figure}[H]
\centering
\includegraphics[width=.99\linewidth]{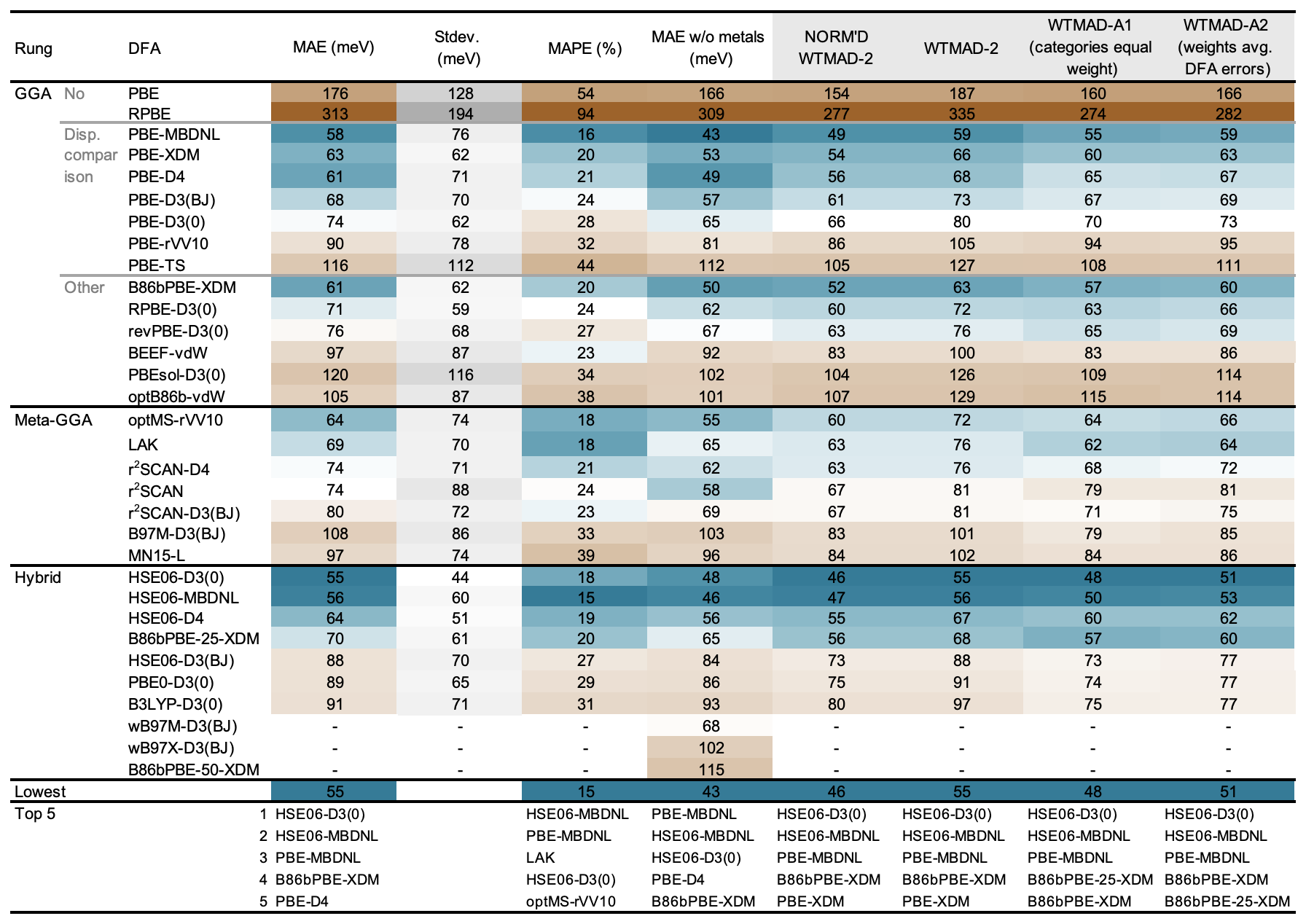}
\caption{Comparison of metrics for all DFAs tested across the CADS36 dataset. The bottom of each column displays the top 5 DFAs for a given metric. Each column is colored according to the range of the largest and smallest errors. The definitions of the alternative weighting schemes (columns highlighted in gray) are given in the above equations \ref{eqn:wtmad-2-normd} to \ref{eqn:wtmad-a2}. Coloring for the MAPE column follows Figs.~3--6 in the main text (0\% blue, 25\% white, 100\% and above brown). The other columns are colored according to the range of errors in that specific column, where the best value is blue, values around 25\% of the range are white, and the worst is brown.}
\label{fig:stats}
\end{figure}

\begin{figure}[H]
    \centering
\includegraphics[width=0.8\linewidth]{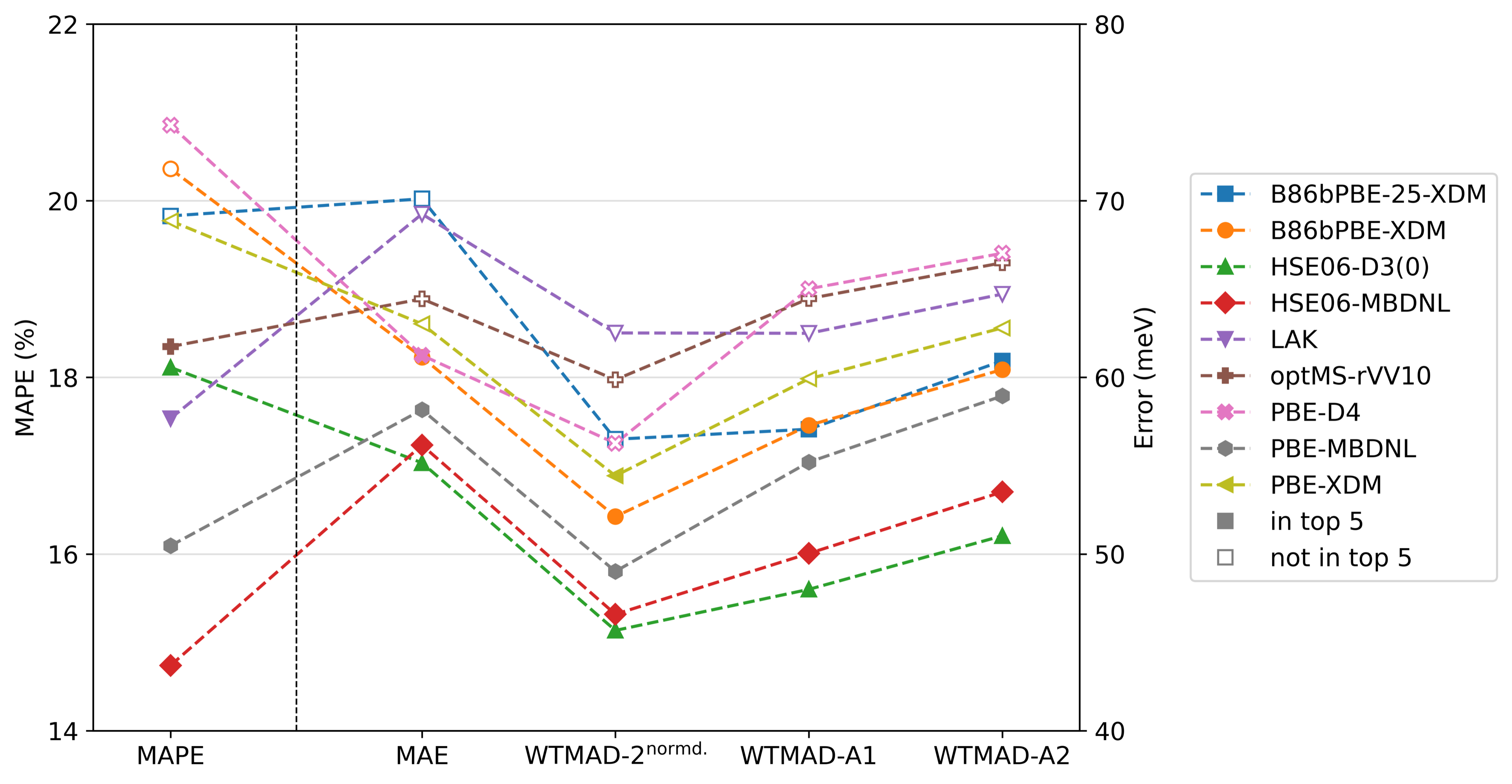}
    \caption{Variation of ranking for the union of all top 5 DFAs with differing metrics/weighting schemes. Filled markers are in the top 5 performers by the given metric, unfilled markers are not in the top 5.}
    \label{fig:variation}
\end{figure}

We now consider the effect of different weighting schemes on the ranking of DFAs. In the below Figures \ref{fig:stats} and \ref{fig:variation} we give results for the following weighting scheme alternatives:

\begin{equation}
    \mathrm{WTMAD\text{-}2^{normd.}} =
    \frac{1}{\sum_{i}^{4}\frac{N_i}{N_\mathrm{tot}}\,
    \frac{\overline{|\Delta E|}_\mathrm{tot}}{\overline{|\Delta E|}_{i}}}
    \sum_{i}^{4}\frac{N_i}{N_\mathrm{tot}}\,
    \frac{\overline{|\Delta E|}_\mathrm{tot}}{\overline{|\Delta E|}_{i}}\,
    \mathrm{MAE}_i~,
\label{eqn:wtmad-2-normd}
\end{equation}

\begin{equation}
    \mathrm{WTMAD\text{-}2} =
    \sum_{i}^{4}\frac{N_i}{N_\mathrm{tot}}\,
    \frac{\overline{|\Delta E|}_\mathrm{tot}}{\overline{|\Delta E|}_{i}}\,
    \mathrm{MAE}_i~,
\label{eqn:wtmad-2}
\end{equation}

\begin{equation}
    \mathrm{WTMAD\text{-}A1} =
    \frac{1}{\sum_{i}^{4}
    \frac{\overline{|\Delta E|}_\mathrm{tot}}{\overline{|\Delta E|}_{i}}}
    \sum_{i}^{4}\,
    \frac{\overline{|\Delta E|}_\mathrm{tot}}{\overline{|\Delta E|}_{i}}\,
    \mathrm{MAE}_i~,
\label{eqn:wtmad-a1}
\end{equation}

\begin{equation}
    \mathrm{WTMAD\text{-}A2} =
    \frac{1}{\sum_i^4    \frac{\mathrm{MAE_{tot}^{all\text{-}DFAs}}}{\mathrm{MAE_{i}^{all\text{-}DFAs}}}}
    \sum_{i}^{4}\,
    \frac{\mathrm{MAE_{tot}^{all\text{-}DFAs}}}{\mathrm{MAE_{i}^{all\text{-}DFAs}}}\,
    \mathrm{MAE}_i~,
\label{eqn:wtmad-a2}
\end{equation}

where the sum runs over the four subsets, $N_i$ is the number of adsorbate--surface combinations in subset $i$, $N_\mathrm{tot}$ is the number of adsorbate--surface combinations in the entire CADS36 set ($N_\mathrm{tot}=36$), $\overline{|\Delta E|}_\mathrm{tot}$ is the average absolute reference energy in CADS36, $\overline{|\Delta E|}_i$ is the average absolute reference energy in subset $i$, $\mathrm{MAE}_i$ is the MAE of a given DFA on subset $i$, $\mathrm{MAE_{tot}^{all\text{-}DFAs}}$ is the mean absolute error of all tested DFAs on all of CADS36 ($\mathrm{MAE_{tot}^{all\text{-}DFAs}}$ = 91~meV), and $\mathrm{MAE_{i}^{all\text{-}DFAs}}$ is the mean absolute error of all tested DFAs on subset $i$.

\begin{figure}[H]
\centering
\includegraphics[width=.6\linewidth]{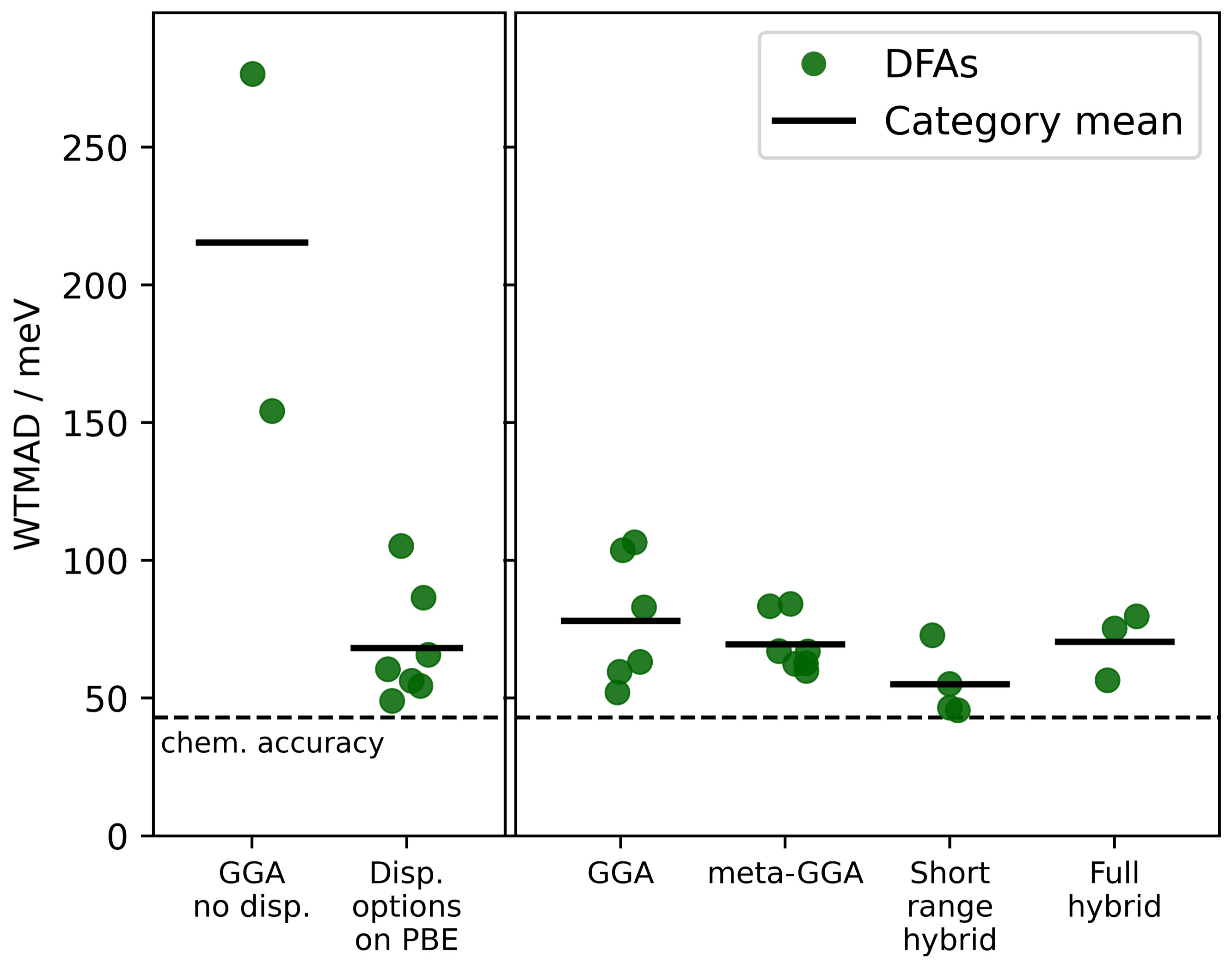}
\caption{Overview of performance of different types of DFAs on the full CADS36 dataset. Full hybrids in this comparison exclude those for which a WTMAD could not be obtained due to missing data on the metals subset. These results may initially suggest an improvement moving up Jacob's ladder, however when excluding the particularly poor-performing DFAs in the GGA category, the trend is mostly flat.}
\label{fig:beeswarm}
\end{figure}

\begin{figure}[H]
\centering
\includegraphics[width=.5\linewidth]{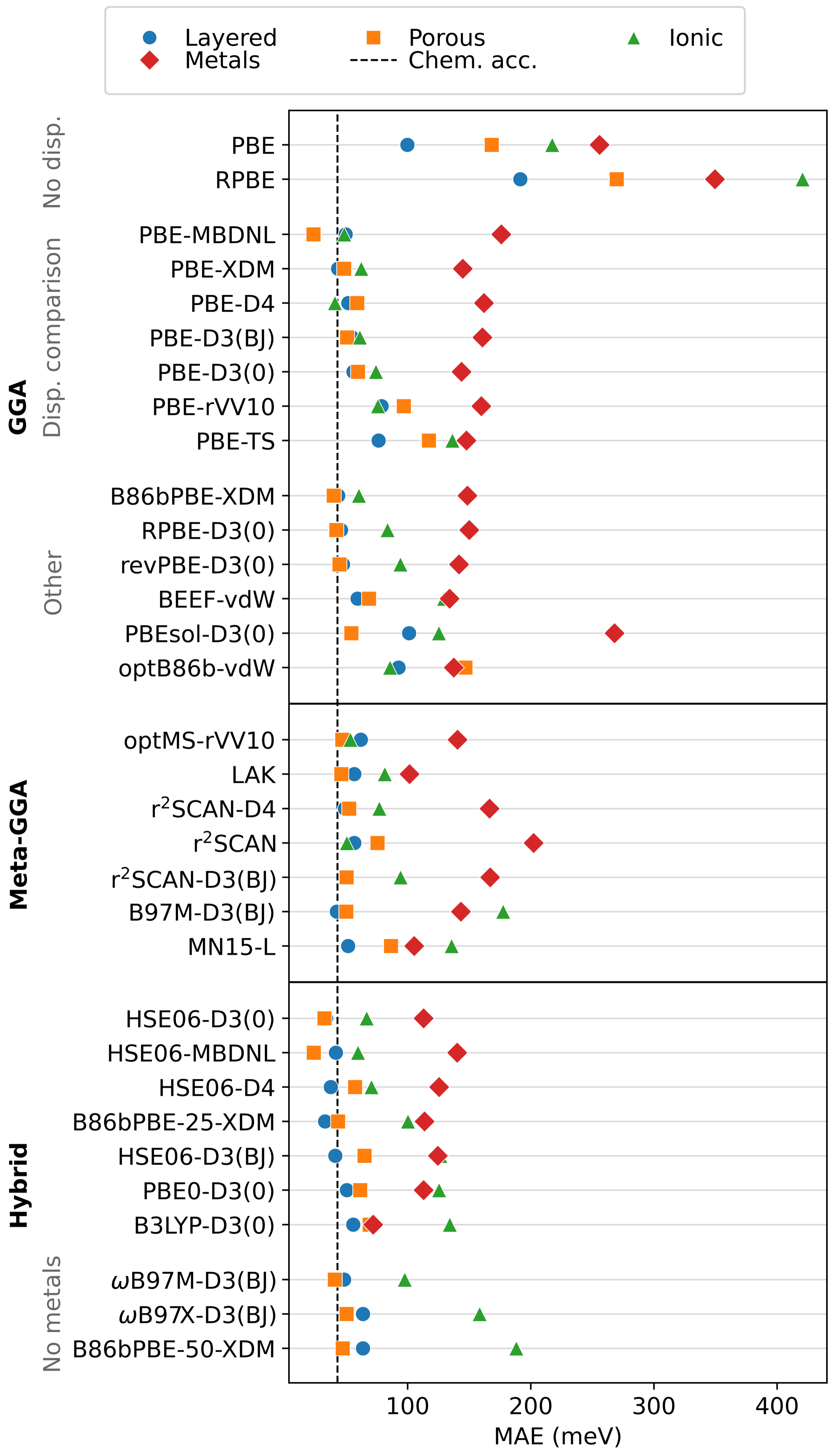}
\caption{Mean absolute errors on the four subsets which make up the CADS36 dataset. DFAs are sorted by their WTMAD in each category as in Fig. 2. 
Only the ``Dispersion comparison'' category exhibits clear upward trends in the MAEs for the layered, porous and ionic subsets when moving down the category of DFAs (i.e. with increasing WTMAD). 
For all other categories the performance on individual subsets does not match the ranking given by the WTMAD. 
From this apparently random variation in the four series of each of the subsets, it may be concluded that the performance of a DFA on a particular subset is not well predicted by its WTMAD. 
The largest MAEs are almost always seen for the metals subset. 
The best-performing DFAs for the individual categories are B86bPBE-25-XDM for layered surfaces, PBE-MBDNL for porous surfaces, PBE-D4 for ionic surfaces, and (perhaps surprisingly) B3LYP-D3(0) for metal surfaces, noting that the metals subset contains a small sample of only 4 points.
}
\label{fig:dots}
\end{figure}

\begin{figure}[H]
\centering
\includegraphics[width=.8\linewidth]{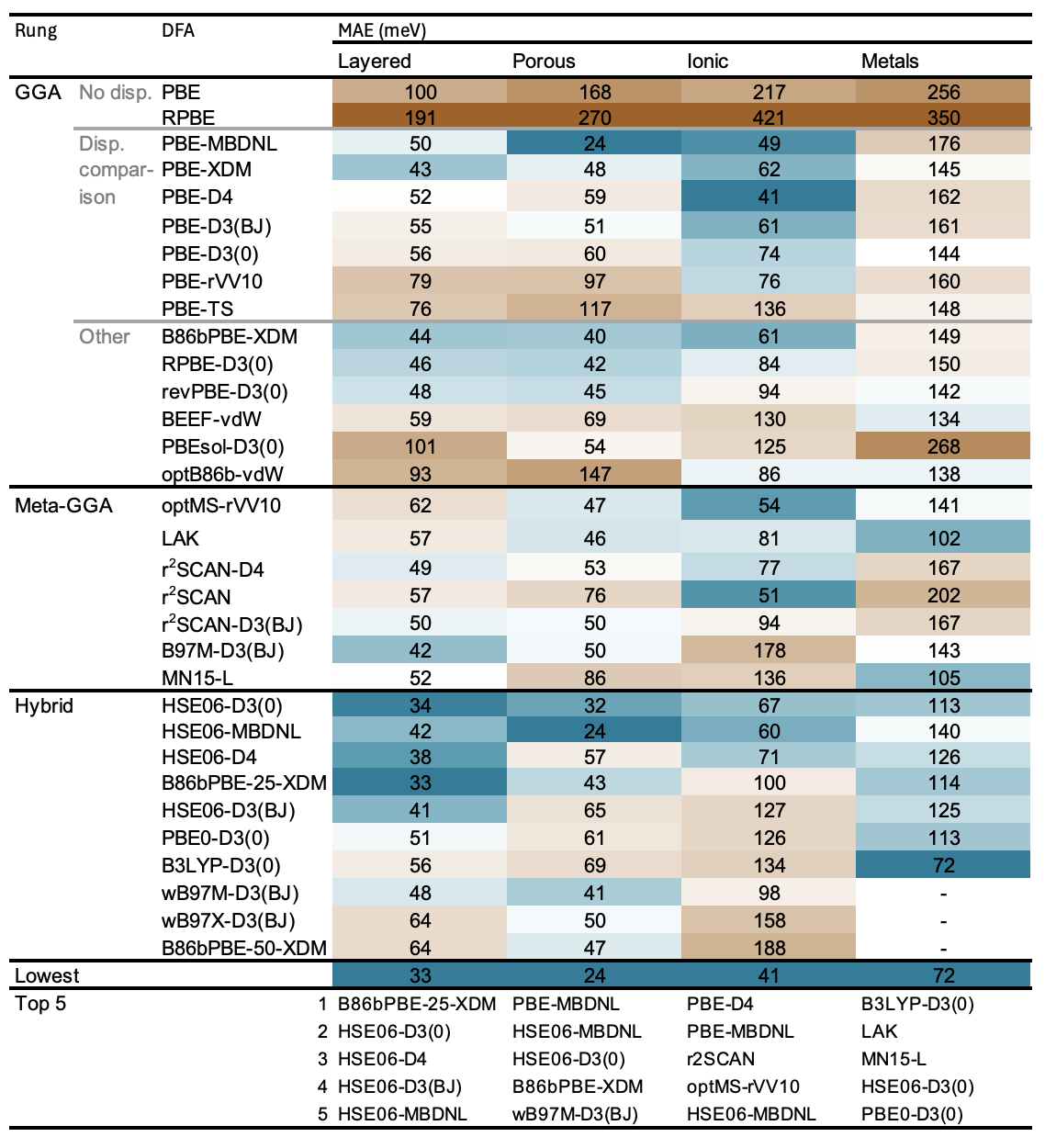}
\caption{Mean absolute errors on the four subsets which make up the CADS36 dataset, in table format.}
\label{fig:subsets-maes}
\end{figure}

\begin{figure}[H]
    \centering
\includegraphics[width=0.85\linewidth]{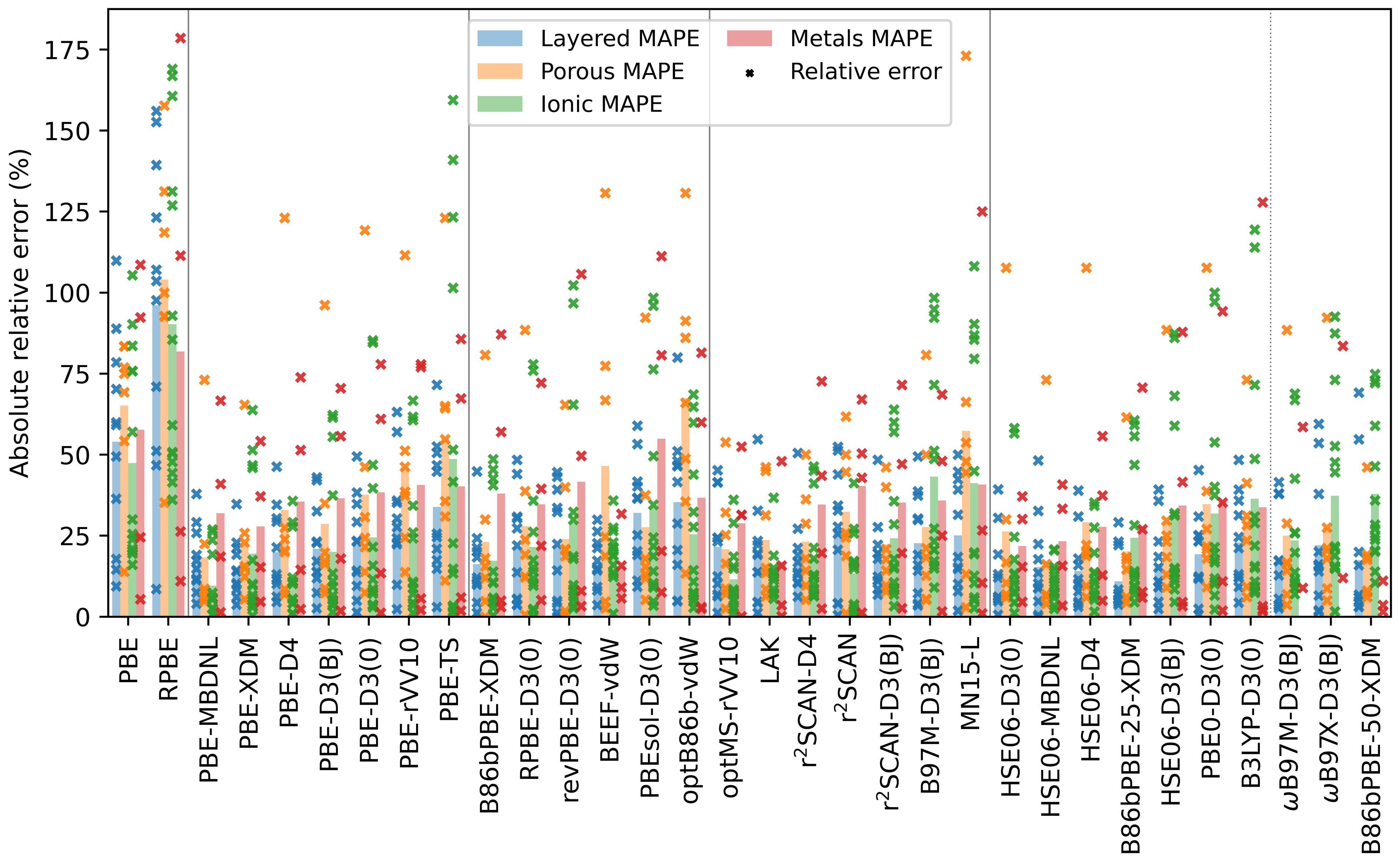}
    \caption{Detailed overview of DFA errors on CADS36 resolved by subset (bars) and individual adsorbate--surface combination (crosses). B86bPBE-50-XDM, $\omega$B97X-D3(BJ) and $\omega$B97M-D3(BJ) have no metals MAE bars as some of their values in this category did not converge.}
    \label{fig:scatter}
\end{figure}

\begin{figure}[H]
\centering
\includegraphics[width=.8\linewidth]{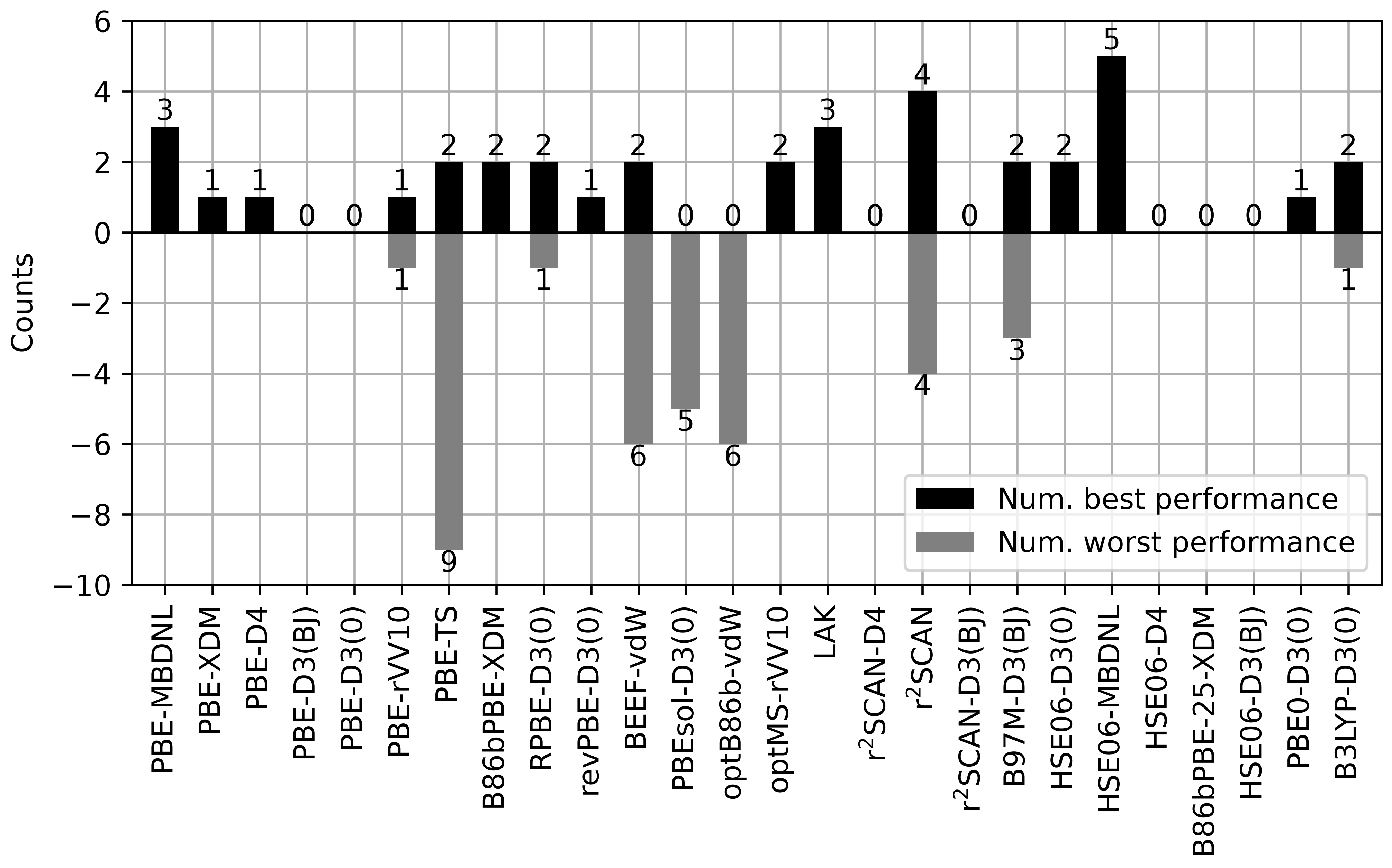}
\caption{Analysis of how often (for how many adsorbate--surface combinations) each DFA is the best or worst performer on the CADS36 dataset. This figure excludes dispersionless PBE and RPBE as these are otherwise the worst performers for almost every adsorbate--surface combination. It also excludes B86bPBE-50-XDM, $\omega$B97X-D3(BJ) and $\omega$B97M-D3(BJ) for consistency.}
\end{figure}

\begin{figure}[H]
\centering
\includegraphics[width=.5\linewidth]{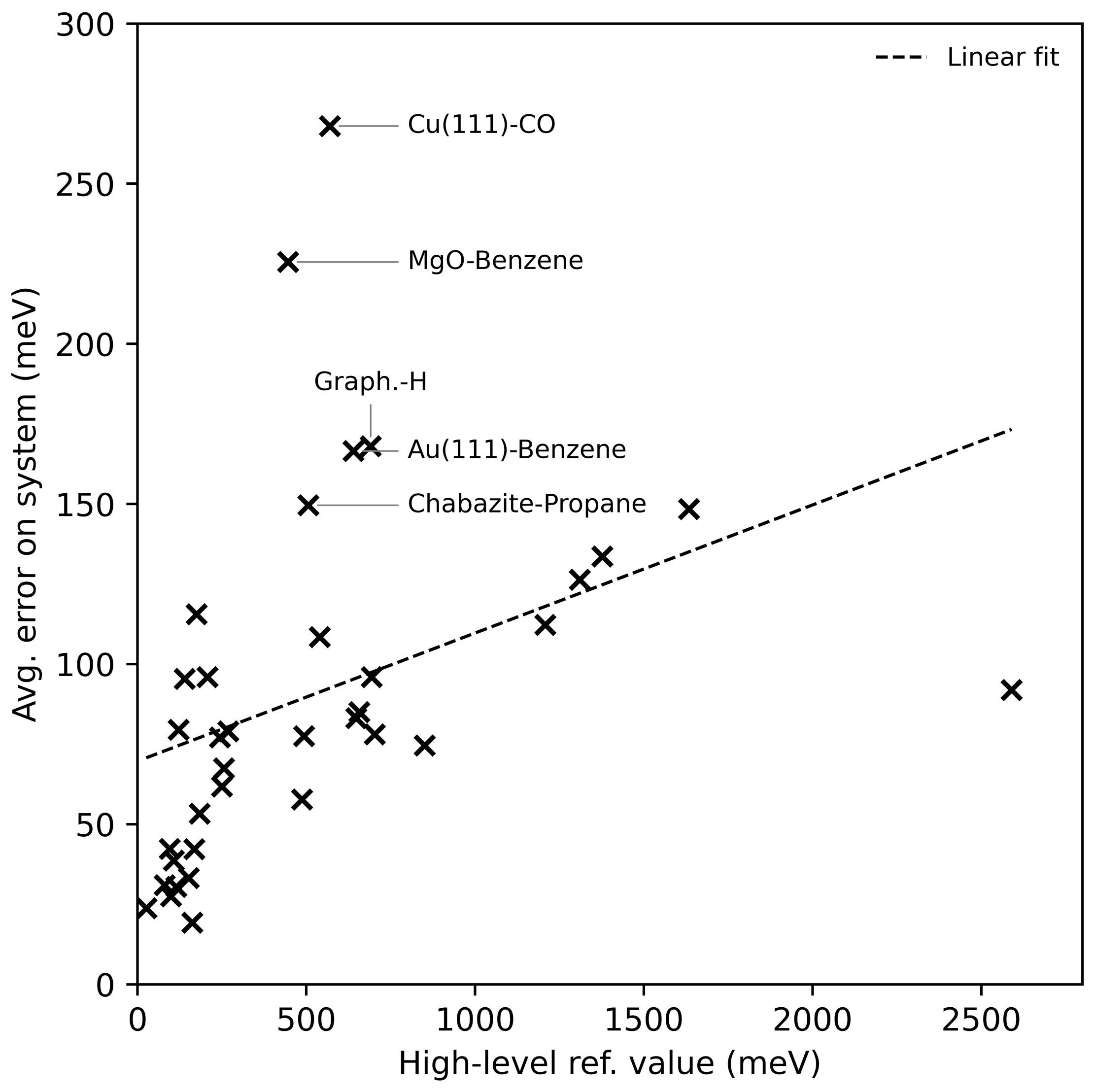}
\caption{Correlation between the absolute value of the reference value and the mean absolute errors over all DFAs for a given system. 
Systems with particularly large errors compared to the magnitude of their reference values are highlighted.
}
\label{fig:mag_vs_mae}
\end{figure}

\begin{figure}[H]
\centering
\includegraphics[width=.5\linewidth]{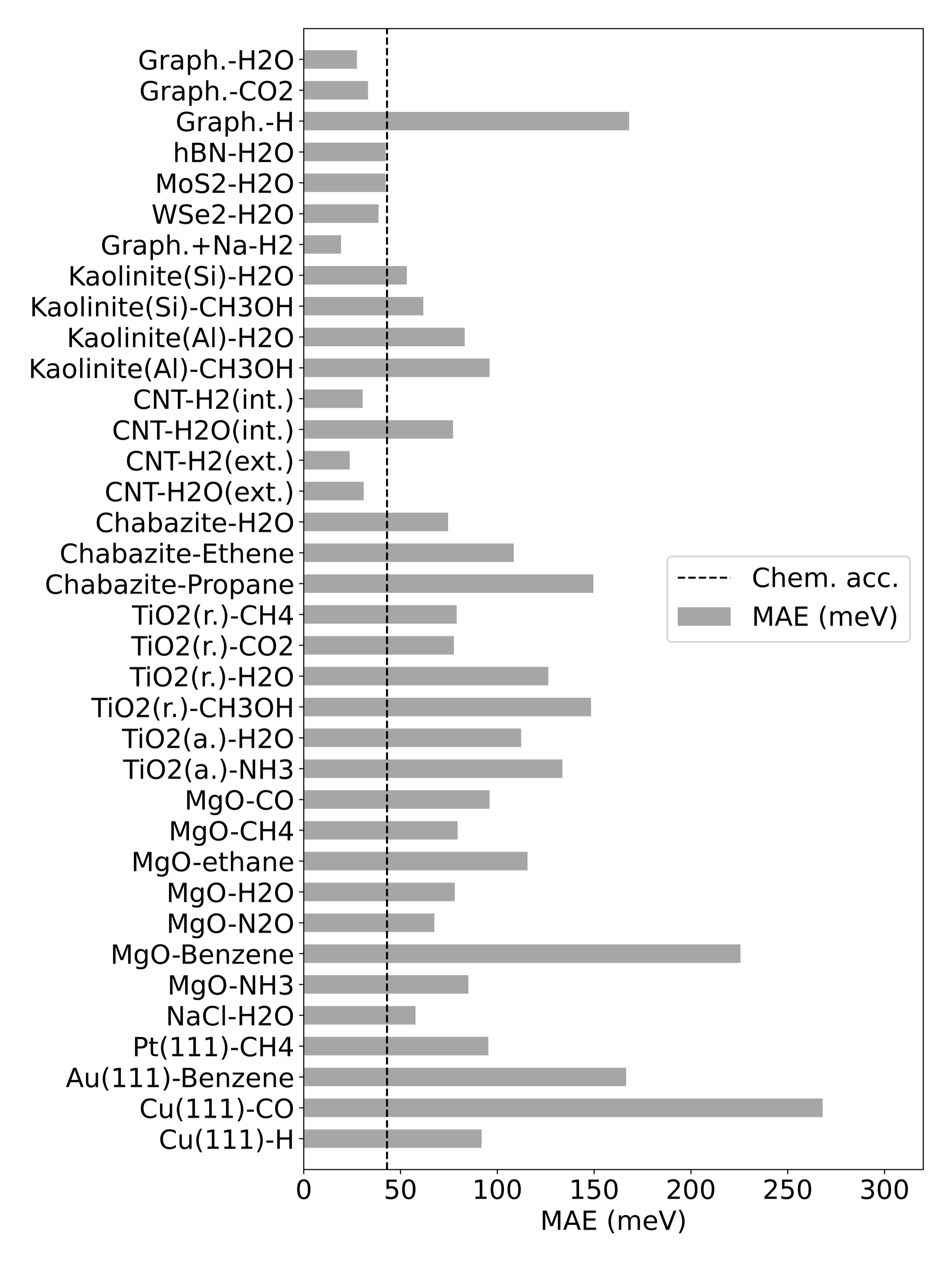}
\caption{Mean absolute errors over all DFAs for all systems in the CADS36 dataset, indicative of the variation in difficulty between the systems.}
\label{fig:mae-by-sys}
\end{figure}

\newpage
\FloatBarrier
\section{Convergence on metals with hybrid DFAs}
\label{sec:Convergence_of_adsorption_energies_on_metals_with_certain_hybrid_DFAs}

As noted in the main text, partial convergence problems were encountered for CH$_4$--Pt(111), Benzene--Au(111) and CO--Cu(111) with B86bPBE-50-XDM, $\mathrm{\omega}$B97X-D3(BJ) and $\mathrm{\omega}$B97M-D3(BJ) in FHI-aims. 
These issues are partly explained by the problems of applying exact exchange to metals, as unscreened exact exchange introduces unphysical properties in metals,\cite{janesko_screened_2009} partially filled states are not formally correct in Hartree-Fock theory,\cite{bach_there_1994} SCF convergence is generally more challenging in metals,\cite{rabuck_improving_1999,woods_computing_2019} and SCF convergence is more challenging for exact exchange calculations.\cite{hu_projected_2017} This is exacerbated by the high cost of these calculations which limits the number of approaches that can be tested.
The following approaches were tried: 
\begin{itemize}
    \item starting from larger smearing values,
    \item starting from converged electron densities from various DFAs,
    \item adjusting mixing settings,
    \item Kerker preconditioning,
    \item and combinations of the aforementioned approaches. 
\end{itemize}

\FloatBarrier
\section{Counterpoise corrections}
\label{sec:Counterpoise_corrections}

As FHI-aims calculations use numeric atom-centered orbitals, we use counterpoise corrections for all FHI-aims adsorption energies to correct for the resulting basis-set superposition error (BSSE), using the method of Boys and Bernardi.\cite{boys_calculation_1970}
Writing $E_X^{Y}$ for the energy of fragment $X$ computed in the basis set of $Y$, with S the surface (slab)
and A the adsorbate, the uncorrected interaction energy is:
\begin{equation}
  E_\mathrm{int}^{\mathrm{uncorrected}} = E_\mathrm{SA}^{\mathrm{SA}} - E_\mathrm{S}^{\mathrm{S}} - E_\mathrm{A}^{\mathrm{A}} ,
\end{equation}
where the clean surface and the isolated molecule are computed in their own reference geometries and
cells. The BSSE was evaluated with four additional single-point calculations. All four use the geometry,
periodic cell, $k$-point grid and numerical settings of the adsorbed complex, with each fragment frozen in
its adsorbed geometry:
\begin{align}
  \mathrm{BSSE} &= (E_\mathrm{S-frozen}^{\mathrm{SA}} - E_\mathrm{S-frozen}^{\mathrm{S}})
                 + (E_\mathrm{A-frozen}^{\mathrm{SA}} - E_\mathrm{A-frozen}^{\mathrm{A}}) , \\
  E_\mathrm{int}^\mathrm{CP} &=  
  E_\mathrm{int}^\mathrm{uncorrected} - \mathrm{BSSE} .
\end{align}
In $E_\mathrm{S-frozen}^{\mathrm{SA}}$ and $E_\mathrm{A-frozen}^{\mathrm{SA}}$ the atoms of the other fragment are included as
ghost atoms (FHI-aims keyword ``empty''). 
For Na-decorated graphene with three adsorbed H$_2$, the three molecules were treated as one fragment and the BSSE divided by three. Dispersion corrections were removed from all counterpoise calculations. 

The correction was computed with PBE for every system (Table~\ref{tab:si-bsse-pbe}) and, for selected systems, with every FHI-aims DFA used in the benchmark.
These systems are Benzene--MgO and Benzene--Au(111) (Table~\ref{tab:si-bsse-dfa}), as the adsorption of benzene involves more basis functions and these systems exhibit a large BSSE, and H$_2$--CNT(ext.) as this system has a particularly small reference adsorption energy. 
As the range of BSSE variation between DFAs is far smaller for H$_2$--CNT(ext.) than the other two systems, we conclude that this variation scales approximately with the magnitude of the reference adsorption energy.
For these three systems, we use the per-DFA BSSE correction in the benchmark.

{\renewcommand{\arraystretch}{0.9}
\begin{table}[H]
  \centering
  \caption{Counterpoise correction results with PBE (all values in meV).}
  \label{tab:si-bsse-pbe}
  \begin{tabular}{llrrr}
    \toprule
    Surface & Adsorbate & BSSE & $E_\mathrm{int}^{\mathrm{uncorrected}}$ & $E_\mathrm{int}^\mathrm{CP}$ \\
    \midrule
    Graphene        & H$_2$O              &  $-5.5$ &    $-16.3$ &    $-10.8$ \\
    Graphene        & CO$_2$              &  $-3.6$ &     $11.9$ &     $15.5$ \\
    Graphene        & H                   &  $-1.0$ &   $-815.4$ &   $-814.4$ \\
    hBN             & H$_2$O              &  $-4.7$ &    $-43.1$ &    $-38.4$ \\
    MoS$_2$         & H$_2$O              &  $-6.2$ &    $-56.3$ &    $-50.1$ \\
    WSe$_2$         & H$_2$O              &  $-7.9$ &    $-31.2$ &    $-23.3$ \\
    Graphene+Na     & H$_2$               &  $-4.4$ &   $-107.6$ &   $-103.2$ \\
    Kaolinite(Al) & H$_2$O              &  $-8.4$ &   $-595.5$ &   $-587.1$ \\
    Kaolinite(Al)   & CH$_3$OH            &  $-9.3$ &   $-602.4$ &   $-593.1$ \\
    Kaolinite(Si)   & H$_2$O              & $-10.8$ &   $-103.9$ &    $-93.1$ \\
    Kaolinite(Si)   & CH$_3$OH            &  $-9.9$ &   $-112.0$ &   $-102.1$ \\
    CNT             & H$_2$ (external)    &  $-0.7$ &     $-6.6$ &     $-5.9$ \\
    CNT             & H$_2$ (internal)    &  $-1.8$ &    $-20.7$ &    $-18.9$ \\
    CNT             & H$_2$O (external)   &  $-4.9$ &    $-25.1$ &    $-20.2$ \\
    CNT             & H$_2$O (internal)   &  $-6.8$ &    $-82.2$ &    $-75.4$ \\
    Chabazite       & H$_2$O              & $-13.5$ &   $-746.2$ &   $-732.7$ \\
    Chabazite       & Ethene              & $-17.2$ &   $-264.4$ &   $-247.2$ \\
    Chabazite       & Propane             & $-25.5$ &   $-109.1$ &    $-83.6$ \\
    MgO        & CO                  & $-13.4$ &   $-178.1$ &   $-164.7$ \\
    MgO        & H$_2$O              & $-17.1$ &   $-578.4$ &   $-561.3$ \\
    MgO        & CH$_4$              & $-14.1$ &    $-34.5$ &    $-20.4$ \\
    MgO        & Benzene             & $-33.6$ &     $-9.2$ &     $24.4$ \\
    MgO        & Ethane              & $-19.0$ &    $-36.0$ &    $-17.0$ \\
    MgO        & N$_2$O              & $-20.1$ &    $-82.1$ &    $-62.0$ \\
    MgO        & NH$_3$              & $-16.7$ &   $-517.0$ &   $-500.3$ \\
    NaCl       & H$_2$O              &  $-8.5$ &   $-349.4$ &   $-340.9$ \\
    TiO$_2$(r) & CH$_3$OH            & $-23.8$ &  $-1241.3$ &  $-1217.5$ \\
    TiO$_2$(r) & CH$_4$              & $-11.6$ &    $-76.4$ &    $-64.8$ \\
    TiO$_2$(r) & CO$_2$              & $-14.2$ &   $-225.8$ &   $-211.6$ \\
    TiO$_2$(r) & H$_2$O              & $-18.2$ &  $-1073.2$ &  $-1055.0$ \\
    TiO$_2$(a) & NH$_3$              & $-17.8$ &  $-1173.7$ &  $-1155.9$ \\
    TiO$_2$(a) & H$_2$O              & $-18.6$ &   $-972.3$ &   $-953.7$ \\
    Pt(111)         & CH$_4$              &  $-9.7$ &      $2.6$ &     $12.3$ \\
    Au(111)         & Benzene             & $-23.3$ &    $-72.6$ &    $-49.3$ \\
    Cu(111)              & CO                  & $-19.4$ &   $-728.9$ &   $-709.5$ \\
    Cu(111)              & H                   &  $-9.4$ &  $-2459.0$ &  $-2449.6$ \\
    \bottomrule
  \end{tabular}
\end{table}
}

{\renewcommand{\arraystretch}{0.9}
\begin{table}[H]
  \centering
  \caption{BSSE for each DFA used in FHI-aims, on H$_2$--CNT(ext.), Benzene--MgO and Benzene--Au(111) (all values in meV).
  Dispersion-corrected
  variants of one DFA are listed together as they share the same BSSE.}
  \label{tab:si-bsse-dfa}
  \begin{tabular}{lccc}
    \toprule
    Functional & H$_2$--CNT(ext.) & Benzene--MgO & Benzene--Au(111) \\
    \midrule
    PBE, PBE-D3(0), PBE-D3(BJ), PBE-D4,         & $-0.7$ & $-33.6$ & $-23.3$ \\
    \quad PBE-TS, PBE-XDM, PBE-MBDNL          &         &         &         \\
    RPBE, RPBE-D3(0)                           & $-0.8$ & $-32.7$ & $-29.7$ \\
    PBEsol-D3(0)                               & $-0.8$ & $-42.4$ & $-20.2$ \\
    revPBE-D3(0)                               & $-0.6$ & $-32.7$ & $-24.6$ \\
    B86bPBE-XDM                                & $-0.7$ & $-34.0$ & $-21.7$ \\
    r$^2$SCAN, r$^2$SCAN-D3(BJ), r$^2$SCAN-D4             & $-1.8$ & $-50.0$ & $-23.1$ \\
    B97M-D3(BJ)                                & $-5.0$ & $-60.1$ & $-51.5$ \\
    MN15-L                                     & $-4.8$ & $-89.7$ & $-89.1$ \\
    HSE06-D3(0), HSE06-D3(BJ), HSE06-D4,                    & $-0.5$ & $-39.3$ & $-20.1$ \\
    \quad HSE06-MBDNL & & & \\
    PBE0-D3(0)                                 & $-0.8$ & $-40.4$ & $-21.1$ \\
    B3LYP-D3(0)                                & $-0.8$ & $-37.2$ & $-21.0$ \\
    B86bPBE-25-XDM                             & $-1.1$ & $-36.6$ & $-20.4$ \\
    B86bPBE-50-XDM                             & $-2.0$ & $-48.2$ & $-27.3$      \\
    $\omega$B97X-D3(BJ)                        & $-1.5$ & $-43.2$ & --      \\
    $\omega$B97M-D3(BJ)                        & $-2.7$ & $-59.4$ & --      \\
    \bottomrule
  \end{tabular}
\end{table}
}

\newpage
\FloatBarrier
\section{Convergence tests}
\label{sec:Convergence_tests}

{\renewcommand{\arraystretch}{0.9}
\begin{table}[H]
  \centering
  \caption{Comparison of PBE adsorption energies computed with FHI-aims and VASP, indicative of numerical convergence. In 28 of 36 systems, the difference between the two codes is under 15 meV.}
  \label{tab:vasp_aims}
  \small
    \begin{tabular}{llrrr}
      \toprule
      Surface & Adsorbate & \makecell[r]{PBE (FHI-aims)\\(meV)} & \makecell[r]{PBE (VASP)\\(meV)} & \makecell[r]{FHI-aims $-$ VASP\\(meV)} \\
      \midrule
      \multicolumn{5}{l}{\textit{Layered}} \\
      Graphene & H$_2$O & $-10.8$ & $-14.5$ & $3.7$ \\
       & CO$_2$ & $15.5$ & $13.1$ & $2.4$ \\
       & H & $-814.4$ & $-820.6$ & $6.2$ \\
      hBN & H$_2$O & $-38.4$ & $-39.6$ & $1.2$ \\
      MoS$_2$ & H$_2$O & $-50.1$ & $-50.1$ & $0.0$ \\
      WSe$_2$ & H$_2$O & $-23.3$ & $-29.1$ & $5.8$ \\
      Graphene+Na & H$_2$ & $-103.2$ & $-101.9$ & $-1.3$ \\
      Kaolinite (Si face) & H$_2$O & $-93.1$ & $-87.4$ & $-5.7$ \\
       & CH$_3$OH & $-102.1$ & $-97.8$ & $-4.3$ \\
      Kaolinite (Al face) & H$_2$O & $-587.1$ & $-609.0$ & $21.9$ \\
       & CH$_3$OH & $-593.1$ & $-616.3$ & $23.2$ \\
      \midrule
      \multicolumn{5}{l}{\textit{Porous}} \\
      CNT & H$_2$ (internal) & $-18.9$ & $-20.0$ & $1.1$ \\
       & H$_2$O (internal) & $-75.4$ & $-77.1$ & $1.7$ \\
       & H$_2$ (external) & $-5.9$ & $-7.4$ & $1.5$ \\
       & H$_2$O (external) & $-20.2$ & $-22.6$ & $2.4$ \\
      Chabazite & H$_2$O & $-732.7$ & $-747.5$ & $14.8$ \\
       & Ethene & $-247.2$ & $-252.4$ & $5.2$ \\
       & Propane & $-83.6$ & $-86.1$ & $2.5$ \\
      \midrule
      \multicolumn{5}{l}{\textit{Ionic}} \\
      TiO$_2$ (rutile) & CH$_4$ & $-64.8$ & $-76.8$ & $12.0$ \\
       & CO$_2$ & $-211.6$ & $-234.1$ & $22.5$ \\
       & H$_2$O & $-1055.0$ & $-1077.3$ & $22.3$ \\
       & CH$_3$OH & $-1217.5$ & $-1245.4$ & $27.9$ \\
      TiO$_2$ (anatase) & H$_2$O & $-953.7$ & $-973.8$ & $20.1$ \\
       & NH$_3$ & $-1155.9$ & $-1172.0$ & $16.1$ \\
      MgO & CO & $-164.7$ & $-164.8$ & $0.1$ \\
       & CH$_4$ & $-20.4$ & $-22.1$ & $1.7$ \\
       & Ethane & $-17.0$ & $-18.2$ & $1.2$ \\
       & H$_2$O & $-561.3$ & $-578.2$ & $16.9$ \\
       & N$_2$O & $-62.0$ & $-67.3$ & $5.3$ \\
       & Benzene & $24.4$ & $25.3$ & $-0.9$ \\
       & NH$_3$ & $-500.3$ & $-507.2$ & $6.9$ \\
      NaCl & H$_2$O & $-340.9$ & $-347.0$ & $6.1$ \\
      \midrule
      \multicolumn{5}{l}{\textit{Metals}} \\
      Pt(111) & CH$_4$ & $12.3$ & $11.6$ & $0.7$ \\
      Au(111) & Benzene & $-49.3$ & $-48.5$ & $-0.8$ \\
      Cu(111) & CO & $-709.5$ & $-696.9$ & $-12.6$ \\
       & H & $-2449.6$ & $-2439.9$ & $-9.7$ \\
      \midrule\midrule
      MAE & & & & $8.0$ \\
      MSE & & & & $6.1$ \\
      \bottomrule
    \end{tabular}
\end{table}
}

\newpage
\FloatBarrier
\section{Convergence tests for X23 calculations}
\label{sec:Additional_convergence_tests}

\begin{figure}[H]
\centering
\includegraphics[width=.7\linewidth]{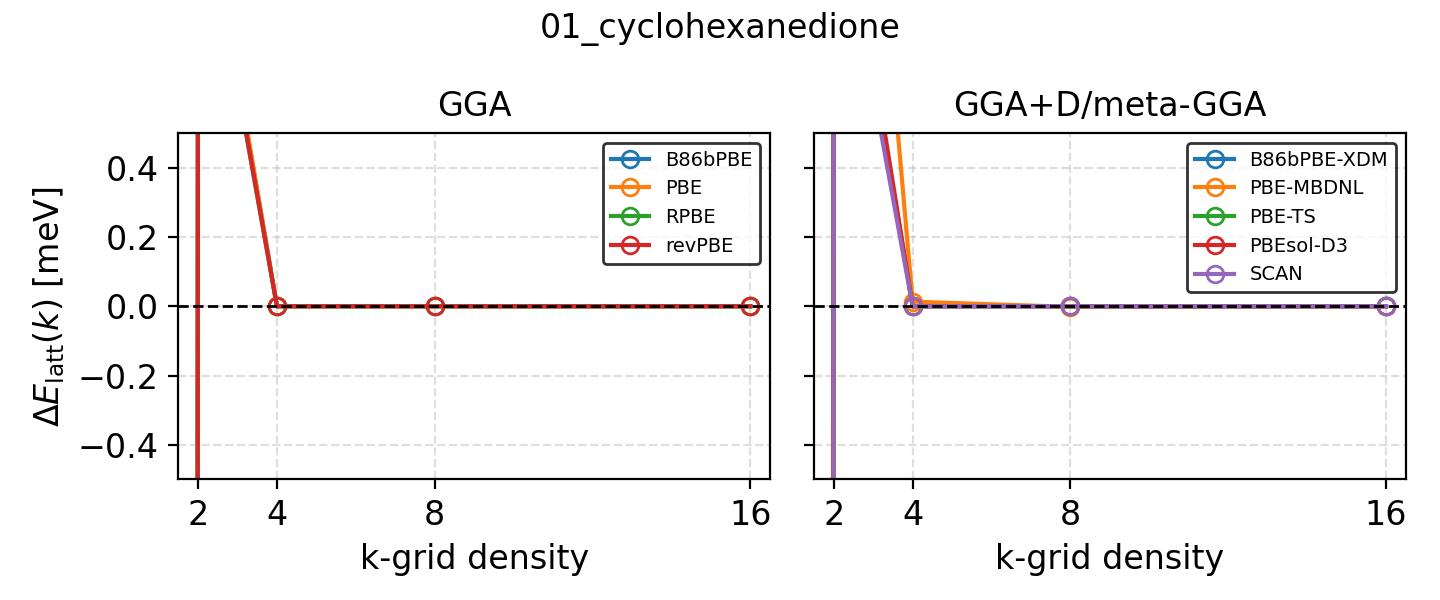}
\caption{Sample k-point grid convergence test for cyclohexanedione.}
\end{figure}

\begin{figure}[H]
\centering
\includegraphics[width=.7\linewidth]{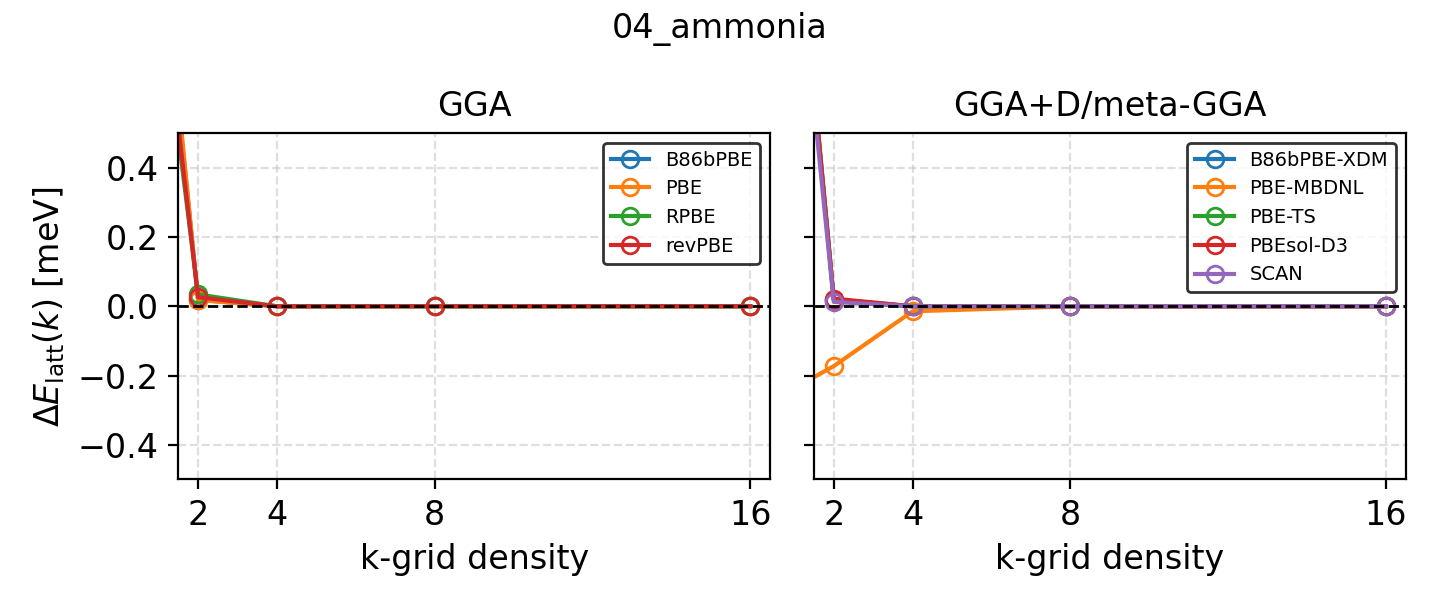}
\caption{Sample k-point grid convergence test for ammonia.}
\end{figure}

\begin{figure}[H]
\centering
\includegraphics[width=.9\linewidth]{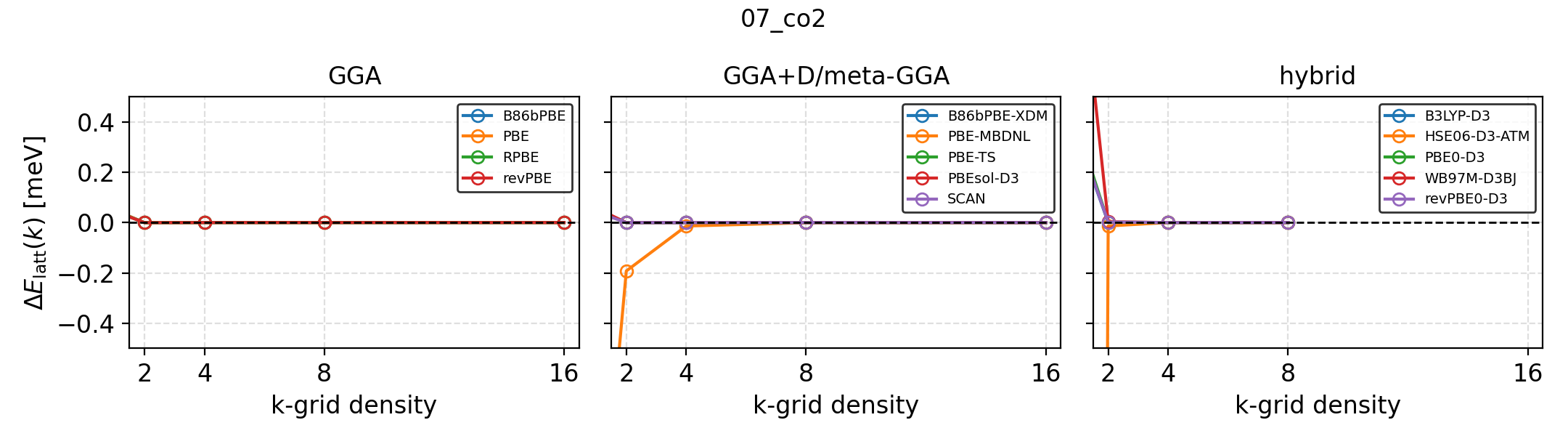}
\caption{Sample k-point grid convergence test for CO$_2$.}
\end{figure}

\newpage
\bibliography{references}